\documentclass[journal]{IEEEtran}
\usepackage{graphicx}
\usepackage{comment}
\usepackage{amsmath,amssymb,amsthm,mathtools,amsfonts}
\usepackage{bm}
\usepackage{microtype}
\usepackage{hyperref}
\usepackage{siunitx}
\usepackage{glossaries-extra}
\usepackage[utf8]{inputenc}
\usepackage[T1]{fontenc}

\usepackage{algorithm}
\usepackage{algorithmic}
\usepackage{bbm}
\usepackage{dsfont}

\usepackage{pgfplots}
\usepgfplotslibrary{groupplots,dateplot}
\usetikzlibrary{patterns,shapes.arrows}
\pgfplotsset{compat=newest}

\glsdisablehyper
\usepackage{cleveref}
\usepackage{csquotes}
\DeclareUnicodeCharacter{2212}{−}

\DeclareMathOperator*{\argmax}{arg\,max}
\DeclareMathOperator*{\argmin}{arg\,min}

\usepackage[
    backend=biber,
    style=ieee,
    url=false,
    doi=false,
    isbn=false,
    eprint=false,
    maxbibnames=3,
    minbibnames=1
]{biblatex}
\AtBeginBibliography{\footnotesize}
\AtEveryBibitem{\clearlist{language}\clearfield{note}\clearfield{extra}}
\usepackage{booktabs}
\usepackage{multirow}

\def\grad{\mathbf{g}}
\def\p{\mathbf{p}}
\def\z{\mathbf{z}}
\def\w{\mathbf{w}}

\def\vtau{\boldsymbol{\tau}}
\def\logl{\ell}
\def\v{\mathbf{v}}
\def\t{\mathbf{t}}
\def\x{\mathbf{x}}

\def\a{\mathbf{a}}

\def\reals{\mathbb{R}}

\let\Gamma\varGamma
\def\z{\mathbf{z}}

\def\prox{\mathrm{prox}}

\title{
Sparse-ILT Densities for Spectroscopy:\texorpdfstring{\\}{ }Recovering Lifetime Distributions\texorpdfstring{\\}{ }in Standard-FOV Clinical PET
}
\author{%
    Aleix Boquet-Pujadas, Lars Gerchow, Carlos Vigo, Irene A. Burger, \\ Mirja C. Nolff, Patricia Beer, Valerie Treyer, and Benjamín Béjar
    \thanks{%
        Corresponding author: A. Boquet-Pujadas (e-mail: aleix.boquet-i-pujadas@psi.ch). A. Boquet-Pujadas and B. Béjar are with the Swiss Data Science Center, Paul Scherrer Institute, Villigen. L. Gerchow and I. A. Burger are with the D-HEST, ETHZ, Zurich. I. A. Burger and V. Treyer are with the Department of Nuclear Medicine, University Hospital Zurich, Zurich. I. A. Burger is also with the Department of Nuclear Medicine, Kantonsspital Baden, affiliated Hospital for Research and Teaching of the Faculty of Medicine of the University of Zurich, Baden. C. Vigo is with the Department of Physics, ETHZ, Zurich. M. C. Nolff and P. Beer are with the Clinic for Small Animal Surgery, Vetsuisse Faculty, UZH, Zurich.
        The veterinary study was approved by the Cantonal Veterinary Office of Zurich (licence no. ZH059/2024).
    }
}
\begin{document}
\maketitle

\begin{abstract}
Positron annihilation lifetime spectroscopy could complement PET imaging within the same acquisition by providing information on tissue oxygenation and molecular-scale structure relevant to cancer characterization, but is challenging on clinical scanners because counts are scarce and acquisition protocols are fixed.
We approach the problem through continuous density estimation to avoid binning.
Our statistical model captures both the physics of positron annihilation and the effects of hardware and post-processing in acquisition systems. This includes a correction for censoring, which otherwise shortens the longer lifescales.
We formulate lifetime reconstruction as a likelihood estimation problem over the model's inverse Laplace transform (ILT) to leverage linearity and computational efficiency, while mitigating grid limitations by jointly pruning excess timescales with a sparsity prior. We validate the approach on simulated and clinical PET data, demonstrating the feasibility of recovering lifetime
distributions across different anatomical regions
in acquisitions with an unmodified standard-FOV commercial scanner. Code will be available at~\href{https://github.com/AleixBP/PASTIS}{github.com/AleixBP/PASTIS} and generalizes to exponential-mixture spectroscopy in measurements affected by windowing, censoring, or detector noise.
\end{abstract}

\section{Introduction}

Positron annihilation lifetime spectroscopy (PALS) provides insight into material and tissue composition by probing the distribution of positron lifetimes within the sample, i.e., the time it takes for an emitted positron to annihilate with an electron, which generates a pair of back-to-back photons~\cite{mitchell2018,hourlier2024}. In positron emission tomography (PET), positrons are generated by the decay of radiotracers injected into the patient, and images are formed by localizing the annihilations from the detected photon pairs.
With a radionuclide that also emits a prompt gamma ray at the positron's creation, the delay to the photon pair gives the positron's lifetime, potentially allowing spatially resolved PALS measurements to be obtained opportunistically, without additional interventions or procedures~\cite{hourlier2024,moskal2025}. This approach could provide complementary information relevant to medical applications, including cancer characterization, where tissue oxygenation and, more generally, tissue structure at the molecular scale have been identified as potential diagnostic targets~\cite{shibuya2020,moskal2021,huang2025}.

Applying PALS in PET is especially challenging. First, the heterogeneity of materials and tissues means the lifetime distributions vary across the sample. Second, lifetimes are not observed directly; the measured signal is shaped by scanner geometry, timing resolution, background processes, and complex hardware effects. These challenges are more pronounced in clinical PET, where acquisition protocols and complex post-processing pipelines cannot be adapted and data collection is limited by patient exposure---so most applications have focused on research scanners such as the J-PET~\cite{moskal2024,huang2024}. Very recent work on clinical long-axial-FOV scanners, from phantoms~\cite{steinberger_positronium_2024} to first in vivo measurements~\cite{mercolli2026vivo,mercolli2025vivo}, found even the most favorable PET radionuclide for such measurements ($^{44}\mathrm{Sc}$) challenged by random-coincidence background~\cite{mercolli_first_2025}, despite the increased sensitivity of such systems. In fact, long-axial-FOV scanners have been argued to be the only ones with a chance of collecting the necessary count statistics in vivo~\cite{mercolli2026vivo}.

The goal of PALS is to extract a mixture of exponentials from the lifetime distribution, characterizing the material using a few distinct timescales. Most methods directly fit a small, pre-selected number ($\sim 3$) of exponential components to the measured lifetimes~\cite{kirkegaard_positronfit_1974,kansy_microcomputer_1996,pascual-izarra2009,gu2019,dulski2020}, typically alongside a constant background term but without modeling effects such as censoring. This is intuitive, but requires fixing the number of components and involves highly non-convex optimization due to the exponents~\cite{istratov1999}, making it sensitive to low counts, heavy tails, and initialization, and often without reliable uncertainty quantification. To reduce such ill-posedness, methods sometimes fix two known components---direct annihilation (DA) and para-positronium (p-Ps)---leaving only ortho-positronium (o-Ps) as unknown. This may impose an overly strong prior but has been reported as necessary for convergence on clinical data~\cite{mercolli2026vivo}. Such approaches have recently been applied in proof-of-concept studies on dedicated research scanners~\cite{moskal2024, moskal2021}. A recent grid-based alternative~\cite{shibuya2022} represents the components as a weighted sum of exponentials on a linear-scale grid~\cite{provencher1982, shukla_analysis_1993}. This avoids the non-convex optimization, but introduces unprincipled grid dependence,
reduces physical interpretability, and has been demonstrated on simplified one- and two-component simulations~\cite{shibuya2022}.

Importantly, both types of methods rely on binning to reformulate the problem for $L_2$ function optimization. However, binning loses timing information and becomes unstable in low-count and tail regions~\cite{cash_parameter_1979} (even with Poisson-variance normalization) while detector timing and clock resolution are in practice much finer than the imposed bin quantization.

Such limitations are especially restrictive for clinical PET, where region-level counts are sparse and the underlying material composition may be unknown; further compounding the extensive and opaque processing. To address these challenges, we advocate for a density-estimation perspective and propose a new reconstruction approach. Our contributions are:

\begin{itemize}

    \item A continuous density-estimation framework under maximum-likelihood estimation with theoretical guarantees (strict pseudoconcavity and asymptotic local strict concavity) even in the absence of priors. This naturally handles low-count regions and heavy-tailed distributions while avoiding information loss due to binning and $L_2$-based noise approximations.

    \item A regularized reconstruction method that bridges the strengths of existing PALS approaches. We perform likelihood estimation of the densities over the model’s inverse Laplace transform (ILT) on a Fisher-derived logarithmic grid for linearity and efficiency, while using a sparsity prior to mitigate grid-induced artifacts by automatically selecting the most relevant lifescale components. As a byproduct, the width of the pre-sparsity MLE reconstruction appears to serve as an uncertainty marker, reflecting the limits of component separability. The method is also fast enough for non-parametric bootstrap confidence intervals.

    \item A physical and measurement model that accounts not only for positron annihilation but also for noise, censoring, and hardware effects in acquisition systems such as PET scanners. In particular, we derive the systematic bias introduced by censoring on both lifescales and branching ratios, and show how to correct for it using the background distribution itself.

    \item An in vivo feasibility demonstration on a standard-FOV unmodified Gen2 Discovery MI PET/CT scanner (a widely deployed system) with a $^{44}\mathrm{Sc}$-FAPI-04 radiotracer in a $10\,\si{\minute}$ scan, recovering o-Ps components that differ across anatomical regions. (To our knowledge, the first on a commercial standard-FOV scanner.)

\end{itemize}
We validate our approach against the state of the art and will release the implementation at~\href{https://github.com/AleixBP/PASTIS}{github.com/AleixBP/PASTIS}; while developed for PET, it can also be used for general PALS and spectroscopy problems involving exponential mixtures by switching parts of the measurement model on or off.

\section{Physical Model as a Continuous Distribution}
\begin{figure}
    \centering
    \includegraphics[width=0.93\columnwidth]{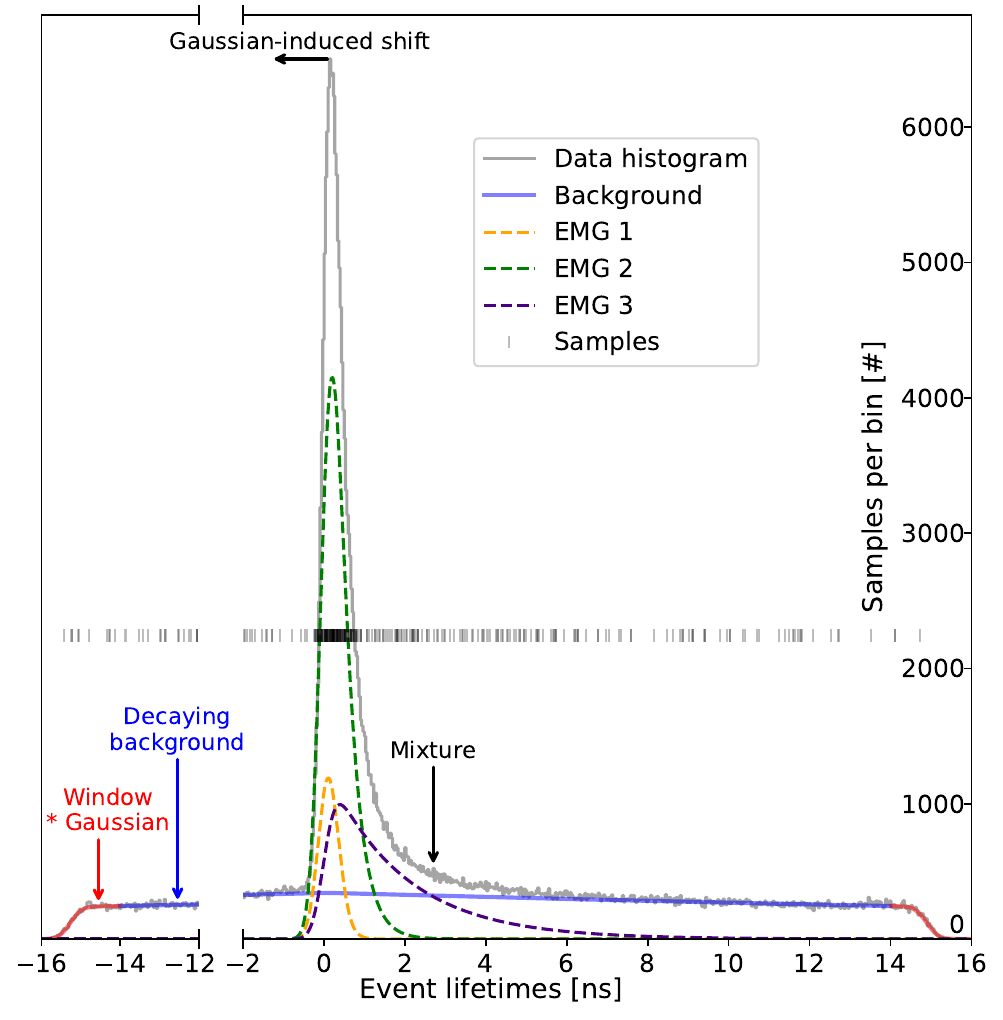}
    \vspace{-10pt}
    \caption{\textbf{Model for the data.} Arrows indicate dominating features at each region. We use a sum of three exponentials convolved with a Gaussian detector response as an example of a mixture. The binned data is from a Gen2 DMI PET/CT scanner with a $^{44}\mathrm{Sc}$-FAPI-04 radiotracer. The aim is to recover the weight and lifescale (exponent) of each of the exponentials. We show the histogram and some of the underlying samples. }
    \label{fig:model}
\end{figure}

Recovering o-Ps lifetimes---a candidate biomarker for cancer characterization---in tissue from PET requires modeling how the measurement pipeline distorts the underlying physical decays. We present a continuous probabilistic model integrating positron decay with the measurement pipeline (hardware effects, noise, post-processing; Fig.~\ref{fig:model}), then abstract it into a compact grid-based operator that generalizes beyond PET.

\subsection{Underlying Positron Lifetime Probability Density Model}
The lifetime $t\in\reals_+$ of a positron is distributed following an exponential probability density function (pdf)
\begin{equation}\label{eq:mixture}
p^e(t; \tau) =  \frac{1}{\tau} \exp\left( -\frac{t}{\tau} \right)\mathds{1}_{t \geq 0}
\end{equation}
with a mean lifetime $\tau\in\reals_+$ that depends on the annihilation mechanism (DA, p-Ps, o-Ps) and on the material (especially for o-Ps). These lifetimes are the time it takes each positron to annihilate with an electron after having lost most of its initial kinetic energy, which happens in a comparatively negligible time scale and is the cause behind the mean-free-path blur.

Due to the overlap of the different mechanisms, as well as that of different materials (when considering a discrete region), the distribution of lifetimes becomes a mixture of some $n_e \in \mathbb{N}$ components
\[
\mathrm{Mixture} = \sum_{k=1}^{n_e} \tilde{\tilde{w}}_k^{e} p^e(t; \tilde{\tau}_k^e)
\]
with weights $\tilde{\tilde{w}}_k^{e}\in[0,1]$ such that $\sum_k \tilde{\tilde{w}}_k^{e} =1$.
We interpret the weights as probabilities on the simplex by conditioning on the total number of observed events, which absorbs the Poisson variability into the component intensities. Physically, the mixture components and their weights reflect the superposition and spatial averaging of the underlying annihilation environments, where each component may aggregate contributions from different materials, material phases, or annihilation processes.%

To distinguish between lifetime samples $t$ (annihilation events) and the characteristic lifetimes $\tilde{\tau}_k^e$ of their corresponding distributions, we hereafter refer to the latter as \textbf{lifescales}.

\subsection{Measurement Process for the Lifetime Samples}
We do not observe the physics of the samples directly, but through our measurement system based on a clinical PET scanner. To model both, we consider the following conceptual map
\begin{equation}
    ( (\mathrm{Mixture}+\mathrm{Background}) \,\mathrm{Laplace} \, \mathrm{Window} ) *\mathrm{Gaussian}. \nonumber
\end{equation}
We emphasize, however, that both the approach and the accompanying code are general to other “measurement” settings, which are often less restrictive.
\subsubsection{Background}
Due to the measurement process, based on photon detection, the annihilation events that we are interested in cannot always be distinguished from other (background) sources of signal. Since we have different sources of samples, this means summing their pdfs:
\begin{equation}\label{eq:pdf_mixture_backg}
\sum_{k=1}^{n_e} \tilde{w}_k^{e} p^e(t; \tilde{\tau}_k^e) + \tilde{w}_b b(t),
\end{equation}
where $b(t):\reals \to \reals_{\geq 0}$ denotes the background-noise distribution, which we take to be uniform over a wide but finite interval (so that $\int_{-\infty}^{\infty} b(t)\,\mathrm{d}t =1$); and where the weights satisfy $\tilde{w}_b+\sum_k \tilde{w}_k^{e} =1$ with $\tilde{\tilde{w}}_k^{e} =\tilde{w}_k^{e}/\sum_l \tilde{w}_l^{e}$.
\subsubsection{Censoring or Survival}
In high-rate measurements, the photon post-processing follows a “first-come-first-served” logic: only the first detected stop signal is recorded. Consequently, a random background photon arriving early will censor any subsequent event~\cite{coleman1972}.
This effect can be modeled as a Poisson survival process, which describes the probability that the system remains untriggered by noise up to a given time. The survival process induces a multiplicative Laplacian filter, $e^{-|t|/\tau_L}$, on the pdf in~\eqref{eq:pdf_mixture_backg}, yielding the observed pdf
\begin{equation}\label{eq:mix_backg_laplace}
\sum_{k=1}^{n_e} w_k^e p^e(t; \tau_k^e) + \frac{w_b}{2\tau_L} e^{-|t|/\tau_L},
\end{equation}
where we assumed for simplicity that the support of the background $b(t)$ is infinite. In the observed form~\eqref{eq:mix_backg_laplace}, the effect of the Laplacian filter on the exponential mixture is effectively absorbed into the decay parameters. Specifically, the lifescales are shifted according to $\tilde{\tau}_k^e = ( \frac{1}{\tau_k^e} - \frac{1}{\tau_L} )^{-1}$ with corresponding weights $ \tilde{w}_k^{e} \propto w_k^e ( 1 + \tilde{\tau}_k^e/\tau_L)$. This introduces a systematic bias that favors shorter lifescales. Specifically, the relative underestimation of the lifescales is
\begin{equation}
\frac{\tilde{\tau}_k^e-\tau_k^e}{\tilde{\tau}_k^e}
=\frac{\tilde{\tau}_k^e}{\tilde{\tau}_k^e+\tau_L},
\end{equation}
meaning that censoring predominantly affects the longer lifescales, precisely those of interest for o-Ps characterization.
The final physical branching ratios of the mixture can then be recovered via the mapping $w_k^e \mapsto \tilde{w}_k^e \mapsto \tilde{\tilde{w}}_k^e$, where the final step enforces normalization, $\tilde{\tilde{w}}_k^e=\tilde{w}_k^e/\sum_k \tilde{w}_k^e$. Note that for numerical convenience we impose $w_b+\sum_k w_k^e =1$ during the reconstruction, especially because $\tau_L$ may be unknown.

\subsubsection{Window Filter}
In addition to the survival rate effect, upon receiving the first event, the event building opens a finite time window during which it accepts potentially related events, ignoring any associations thereafter. After processing the events into lifetimes, we model this as a multiplicative window filter, $\mathds{1}_{t \geq t_l} \mathds{1}_{t \leq t_r}$, acting on~\eqref{eq:mix_backg_laplace}, where $-t_l, t_r \in \reals_+$ are the left and right thresholds, respectively.

\subsubsection{Measurement noise}
The lifetimes are computed from the timing measurements of the three detected photons. In doing so, the uncertainty of the scanner timing propagates (see Section~\ref{sec:clinicaldata}). In particular, the final noise on the lifetimes can be well approximated as additive Gaussian $g(t)$ with standard deviation $\sigma$ and no bias. Since the random variables are summing, this translates into a convolution, yielding a pdf
\begin{equation}\label{eq:mix_backg_laplace_gauss}
p(t) \propto \Bigl(\Bigl(\sum_{k=1}^{n_e} w_k^e p^e(t; \tau_k^e) + \tfrac{w_b}{2\tau_L} e^{-|t|/\tau_L}\Bigr)\mathds{1}_{t \geq t_l} \mathds{1}_{t \leq t_r}\Bigr)*g(t).
\end{equation}

\subsection{Gridding and Vectorization of the Model}
In view of the optimization problem, we revisit equation~\eqref{eq:mix_backg_laplace_gauss}, normalize it, and rewrite it in vector form. We also reformulate the background contribution.

Without a change in notation, we reinterpret equation~\eqref{eq:mix_backg_laplace_gauss} conceptually by viewing the sum in the mixture not as a collection of distinct physical species, but rather as a discretized grid over which we optimize to identify which among many possible species are present. From this perspective, the formulation may be interpreted as an inverse Laplace transform (ILT), where each exponential component corresponds to a Dirac delta in lifetime space. Following the same philosophy, we also discretize the background term so that it can be optimized in the same framework. Specifically, we replace $\frac{w_b}{2\tau_L} e^{-|t|/\tau_L}$ with $\sum_k \frac{w_k^l}{2\tau_k^l} e^{-|t|/\tau_k^l}$, where $\{\tau_k^l\}$ is a set of potential lifescales and the nonnegative weights $w_k^l$ satisfy $\sum_k w_k^l=w_b$.

To rewrite~\eqref{eq:mix_backg_laplace_gauss} into a more accessible form, we write the windowed exponential convolved with a Gaussian,
\begin{align}\label{eq:exp_window_gauss}
p^e_{w, g}(t; \tau, t_r) &= \left( p^e(t; \tau) \mathds{1}_{t \in [t_l,t_r]}\right)* g(t) \nonumber \\ &= p^e_g(t;\tau)-e^{-t_r/\tau}p^e_g(t-t_r;\tau),
\end{align}
as a function of exponentially modified Gaussians (EMGs)
\begin{equation}\label{eq:pg}
p^e_g = p^e(t) * g(t) = \frac{1}{2\tau} \exp\left( \frac{\sigma^2}{2\tau^2} - \frac{t}{\tau} \right) \operatorname{erfc}\left( \frac{\sigma^2/\tau - t}{\sqrt{2}\sigma} \right).
\end{equation}
Each Laplacian in the background can then be written as
\begin{equation}
p^l_{w, g}(t; \tau, t_l, t_r) = \frac{1}{2}\left( p^e_{w, g}(-t; \tau, |t_l|) + p^e_{w, g}(t; \tau, t_r) \right),
\end{equation}
which leads to the pdf model
\begin{equation}\label{eq:pdf}
p(t)= \frac{\sum_{k=1}^{n_e} w_k^e p^e_{w, g}(t; \tau_k^e) + \sum_{k=1}^{n_l} w_k^l p^l_{w, g}(t; \tau_k^l)}{\sum_{k=1}^{n_e} w_k^e a^e_k + \sum_{k=1}^{n_l} w_k^l a^l_k}
\end{equation}
with windowed areas $a^e_k=1-e^{-t_r/\tau_k^e}$ and $a^l_k=1-\frac{1}{2}(e^{t_l/\tau_k^l}+e^{-t_r/\tau_k^l})$ for normalization.

We now vectorize the reformulated pdf~\eqref{eq:pdf} by defining the vectors $\w^e=(w_k^e)_{k=1}^{n_e}\in [0,1]^{n_e}$, $\vtau^e=(\tau_k^e)_{k=1}^{n_e}$, $\a^e=(a_k^e)_{k=1}^{n_e}$ and the vector function $\p^e(t)=(p^e_{w, g}(t; \tau_k^e))_{k=1}^{n_e}:\reals \to \reals^{n_e}_{\geq 0}$. We proceed similarly for the other variables by replacing the sub- and super-scripts $e$ (exponential) for $l$ (Laplacian). Finally, we concatenate both into combined variables so that $\w=[\w^e \mid \w^l]\in [0,1]^{n_p}_{\geq 0}$ with $n_p=n_e+n_l$, etc. For example, $\a = [ \mathbf{1}_{n_e}-e^{-t_r/\vtau^e} \mid \mathbf{1}_{n_l}-\frac{1}{2}e^{t_l/\vtau^l}-\frac{1}{2}e^{-t_r/\vtau^l}]$. This allows us to write our pdf model in a way that is both more compact and more general:
\begin{equation}\label{eq:pdf_vector}
    p(t)=\frac{\w \cdot \p(t)}{\w \cdot \a}.
\end{equation}

\section{The Likelihood of the Acquired Data\texorpdfstring{\\}{ }under the Model}
Let $\{t_k\}_{k=1}^{n_s}$ be a set of measured lifetime samples. We express the probability of observing these samples under our pdf model (given some weights $\w$) as the likelihood $\mathcal{L}(\t | \w)=\prod_{k=1}^{n_s} p(t_k)$. This has a corresponding log-likelihood
\begin{equation}
\logl(\t | \w) = \sum_{k=1}^{n_s} \ln(p(t_k)) = \sum_{k=1}^{n_s} \ln \left( \w \cdot \p(t_k)\right) - n_s\ln \left( \w \cdot \a \right),
\end{equation}
where $\t \in \reals^{n_s}$ are the samples vectorized. Or, more succinctly,
\begin{equation}\label{eq:log-likelihood}
\logl = \mathbf{1}_{n_s} \cdot \ln \circ (P(\w)) - n_s\ln \left( \w \cdot \a  \right),
\end{equation}
where $P:\reals^{n_p} \to \reals^{n_s}$ is a linear operator such that $(P(\w))_k= \w \cdot \p(t_k)$.

The gradient of the log-likelihood with respect to the weights at $\w$ is then
\begin{equation}
 \grad(\w) = (\nabla_\w \{\logl\})  (\w) = P^\intercal (\mathbf{1}_{n_s} \oslash P (\w)) -n_s \frac{\a} {\w \cdot \a},
\end{equation}
and the subsequent Hessian at $\w$ acts on vectors $\v$ as
\begin{equation}\label{eq:hessian}
  (\mathcal{H}_\w \{\logl\})  (\w)[\v] = -P^\intercal ( P(\v) \oslash P (\w)^{\circ 2}) + n_s \frac{\a \otimes \a}{(\w \cdot \a)^2 }(\v)
\end{equation}
and has diagonal
\begin{align}\label{eq:log-likelihood_diag}
   \mathbf{h}(\w) = -(P^{\circ 2})^\intercal(\mathbf{1}_{n_s} \oslash P (\w)^{\circ 2}) + n_s \frac{\a^{\circ 2}}{(\w \cdot \a)^2}.
\end{align}
For clarity, we use $\oslash$, $\ln \circ$, and the superscript $\circ 2$ to denote elementwise division, logarithm, and squaring, respectively.
We can prove (see Appendix~\ref{sec:concavity}) that the log-likelihood~\eqref{eq:log-likelihood} is strictly pseudoconcave on the simplex $\w \cdot \mathbf{1}_{n_p}=1$ and strictly concave around the true weights with probability tending to $1$ (a.a.s.) as $n_s$ grows. In the absence of windowing ($-t_l,t_r \to \infty)$, strict concavity holds everywhere deterministically. (Without windowing the second term in the gradient becomes $-n_s \mathbf{1}$, which is normal to the simplex.) All of these results assume that the vectors $\p(t_k)$ span $\reals^{n_p}$ (i.e., that the matrix of $P$ has full column rank), with additional regularity conditions for the asymptotic result detailed in Appendix~\ref{sec:concavity}.

\section{The Most Probable Lifescales}
Our aim is to find the most probable weights $\w^\star$ given the data samples under our model. To this end, we maximize the likelihood as
\begin{equation}\label{eq:MLE}
  \w^\star = \argmax_{\w \in \reals^{n_p}} \left( \hat{\mathbf{1}}_{n_s} \cdot \ln \circ (P(\w)) -  \ln \left( \w \cdot \a  \right) - i_\Delta(\w)\right),
\end{equation}
where we use the simplex $\Delta = \{\w \in \reals^{n_p} \mid \w \cdot \mathbf{1}_{n_p}=1, \w \succeq 0 \}$ as a constraint, and use the averaging vector $\hat{\mathbf{1}}_{n_s} = \mathbf{1}_{n_s}/n_s $ to work with more meaningful averaged values. We use the equality sign in~\eqref{eq:MLE} to denote that the solution is unique due to strict pseudoconcavity under the aforementioned rank assumption. The most probable weights resulting from~\eqref{eq:MLE} reflect the most likely lifescales.

The simplex constraint makes the maximum likelihood estimation (MLE) problem in~\eqref{eq:MLE} quite well behaved. It provides good scaling bounds for the excess risk (i.e. performance), as well as some adaptivity of the solution to potential underlying sparsity in the data~\cite{li2020}.

\subsection{Sparse Regularization}
While the solution of~\eqref{eq:MLE} is already useful, we seek to further promote sparsity in order to reduce the characterization of the distribution to a small number of lifescale components, effectively eliminating the grid. We incorporate this prior knowledge into the optimization problem by adding a regularization term $r(\w)$, yielding
\begin{equation}\label{eq:MLE_reg}
 \w^\star_\lambda \in \argmax_{\w \in \Delta} \left( \hat{\mathbf{1}}_{n_s} \cdot \ln \circ (P(\w)) -  \ln \left( \w \cdot \a  \right) + r(\w) \right),
\end{equation}
where the simplex constraint is enforced through the solution space to better reflect our choice of algorithm below. We write $\in$ because the solution may no longer be unique. In the absence of windowing, the problem would remain concave for a concave $r$, but a (symmetric) concave $r$ cannot promote sparsity on the simplex: it would have to value the simplex boundary above its barycenter, which contradicts concavity by Jensen's inequality; in particular the $L_1$ norm is inactive since $|\w|_1=1$.
Sparsity-promoting priors studied in the literature include weighted $L_1$ penalties (e.g., by $\w^\star$), the negative squared $L_2$ norm, $L_p$ pseudo-norms ($p<1$), and more ad hoc strategies~\cite{li2020, kyrillidis2013}.

We have found that the regularizer
\begin{equation}\label{eq:sparse_reg_term}
    r(\w) =  -\lambda \| \w \|_{1/2}^{1/2},
\end{equation}
based on the half-quasinorm, provides a good compromise between aggressive sparsity promotion and numerical stability in our setting. Its gradient scales as $1/\sqrt{\w}$, causing small coefficients to experience stronger shrinkage.  Here, $\lambda \in \reals_{\geq 0}$  balances the likelihood of the samples against our prior belief in the sparsity of the underlying distribution. The division by $n_s$ in~\eqref{eq:MLE_reg} makes $\lambda$ more scale-independent. To select $\lambda$, we resort to the Bayesian information criterion (BIC), which argues for the value that minimizes
\begin{equation}\label{eq:bic}
\mathrm{BIC}(\w^\star_\lambda)= s\ln(n_s)-2\logl(\t|\w^\star_\lambda),
\end{equation}
where $s=\|\w^\star_\lambda\|_0$ is the number of nonzero (sparse) parameters. The BIC is motivated by an approximation to the Bayesian marginal log-likelihood (evidence) and rewards good fit to the data while penalizing model complexity.

\section{Optimization for Lifescale Reconstruction}
We now derive optimization algorithms for the MLE and Sparse problems in~\eqref{eq:MLE}, \eqref{eq:MLE_reg} to retrieve $\w^\star$ and $\w^\star_\lambda$.
\subsection{Preliminary Implementation Details}
For simplicity of notation, hereafter and in Appendix~\ref{sec:stable}, we use $\logl$, $\grad$ and $\mathbf{h}$ to denote the log-likelihood and its derivatives normalized by $n_s$, unless otherwise stated.
To handle the extreme tails and varying time scales of the signals, we perform all computations in the log-domain. This prevents numerical underflow where probabilities might otherwise be rounded to zero. To this end, we define a matrix $\mathbf{E} \in \reals^{n_s \times n_p}$ of exponents such that
\begin{equation}\label{eq:exponentmatrix}
\mathbf{E}_{i,j} = \ln(\mathbf{P}_{i,j})= \ln(\p(t_i)_j),
\end{equation}
where $\mathbf{P}$ is the matrix corresponding to the operator $P$. The matrix $\mathbf{E}$ only has to be computed once for each sample set and is then used within the algorithms.
We have derived expressions that exploit it to compute the gradient and likelihood while remaining as long as possible in log-domain (see Appendix~\ref{sec:stable}).
For example,
\begin{equation}\label{eq:grad_logdomain}
\grad(\w) = \mathbf{M}^\intercal_\w \hat{\mathbf{1}}_{n_s}- \frac{\a} {\a \cdot \w},
\end{equation}
where $\mathbf{M}_\w = \exp \circ(\mathbf{E} - \v_\w \otimes \mathbf{1}_{n_p}^\intercal)$ and $(\v_\w)_k = \text{LSE}^+((\mathbf{E} + \mathbf{1}_{n_s} \otimes (\ln \w)^\intercal)_{k, \bullet})$ with Log-Sum-Exp applied along columns.%

\subsection{Accelerated Proximal Gradient Ascent for the MLE Problem}
We solve the MLE problem in~\eqref{eq:MLE} for $\w^\star$ using accelerated proximal gradient ascent (APGA)~\cite{beck2009a}. At each iteration, we need to compute the update step $\prox_{i_\Delta}^{\mu}(\w+\mu \grad(\w))$. This estimate is then further updated via acceleration and momentum.
The gradient is computed going through the log-domain via~\eqref{eq:grad_logdomain}, whereas the proximal operator reduces to the projection $\prox_{i_\Delta}^{\mu}(\w) =\argmin_{\z \in \Delta}\frac{1}{2{\mu}}\|\z-\w \|_2^2 = \mathrm{proj}_{\Delta}(\w)$ onto the simplex. More specifically, it admits the classical form
\begin{equation}\label{eq:simplex_proj}
    \mathrm{proj}_{\Delta}(\w) = (\w-\omega)_+ \text{ with }\omega=\frac1c\left(\sum_{k=1}^{c}w_{(k)}-1\right),
\end{equation}
where $w_{(k)}$, $w_{(k)}\geq w_{(k+1)}$, are the sorted components of $\w$; and the thresholding index $ c = \max \{k \mid w_{(k)}-\frac{1}{k}(\sum_{l=1}^k w_{(l)} - 1) > 0 \}$ is chosen so that the result sums to $1$.

Choosing the step $\mu\in \reals_{\geq 0}$ is not straightforward because a useful Lipschitz bound on the gradient of the data-fit term is difficult to obtain. We were unable to exploit the Hessian diagonal for this purpose, so we resort to setting a small step and implementing Armijo's line search. By strict pseudoconcavity, any stationary point in the simplex reached by APGA is the unique global maximizer.

\begin{algorithm}
\small
\caption{PASTIS}
\label{alg:pastis_algo}
\begin{algorithmic}[1]
\REQUIRE Samples $\mathbf{t}$, noise level $\sigma$, windowing $(t_l,t_r)$, optional grid $\vtau = (\vtau^e,\vtau^l)$, regularization set $\Lambda$, optimization step $\mu$ \vspace{1ex}

\STATE \textbf{Pre-computation}
\STATE Construct logarithmic grid $\vtau$ if not provided
\STATE Compute the log-domain basis matrix $\mathbf{E}$ using~\eqref{eq:exponentmatrix}
\STATE Compute normalization vector $\mathbf{a}$ using~\eqref{eq:pdf}
\STATE Initialize $\w_{\mathrm{init}} \leftarrow \hat{\mathbf{1}}_{n_p}$ \vspace{1ex}

\STATE \textbf{MLE reconstruction}
\STATE $\w^\star
\leftarrow
\mathrm{APGA}(\mathbf{E},\mathbf{a},\w_{\mathrm{init}}, \mu)$ to solve~\eqref{eq:MLE}
\STATE If resolution is insufficient, refine the grid locally. Then go to 3 skipping $6$ for $\w_{\mathrm{init}} \leftarrow \mathrm{regrid}(\w^\star)$
\vspace{1ex}

\STATE \textbf{Sparse-MLE reconstruction}
\STATE $\Lambda \leftarrow \left\{10^k \frac{2}{\sqrt{n_p}} \mathrm{mean}\!\left(|\nabla(\w^\star)|\right)\right\}_{k=-2}^{2}$ \textbf{if} $\Lambda = \emptyset$

\STATE $\w^\star_\lambda
\leftarrow
\mathrm{AMA}
(\mathbf{E}, \mathbf{a}, \w^\star, \lambda, \mu)$ to solve~\eqref{eq:MLE_reg} \textbf{for} $\lambda \in \Lambda$

\STATE $
\w^{\dagger}
\leftarrow
\argmin_{\w^\star_\lambda}
\mathrm{BIC}(\w^\star_\lambda)$ from~\eqref{eq:bic} using $\|\w^\star_\lambda\|_0$
\vspace{1ex}

\STATE \textbf{Post-processing}
\STATE $\tau_L^\dagger \leftarrow
\sum_k w^{\dagger,l}_k \, \tau^l_k / \sum_k w^{\dagger,l}_k$
\STATE $\tilde{\vtau}^{\dagger,e}
\leftarrow \left((\vtau^e)^{-1}- \mathbf{1}(\tau_L^\dagger)^{-1}
\right)^{-1}$
\STATE $\tilde{\w}^{\dagger,e} \leftarrow \w^{\dagger,e} \odot (1 + \tfrac{\tilde{\vtau}^{\dagger,e}}{\tau_L^\dagger})$
\STATE $\tilde{\tilde{\w}}^{\dagger,e} \leftarrow \tilde{\w}^{\dagger,e} / \| \tilde{\w}^{\dagger,e} \|_1$
\vspace{1ex}

\RETURN $\tilde{\tilde{\w}}^{\dagger,e}, \tilde{\vtau}^{\dagger,e}, \tau_L^\dagger$
\end{algorithmic}
\end{algorithm}

\subsection{Accelerated Mirror Ascent for the Sparse-MLE Problem}
To solve the regularized MLE problem in~\eqref{eq:MLE_reg}, we initialize the optimization at the previous solution $\w^\star$, since the objective is generally non-concave. Starting from there, we use Mirror Ascent (MA) with the Kullback-Leibler (KL) divergence $d_{\mathrm{KL}}$ as the generating distance, rather than the Euclidean distance induced by the $L_2$ norm, which would lead to gradient ascent. This choice is natural because our objective is a log-likelihood of a mixture distribution, and $\w$ itself parametrizes a probability distribution on the simplex. The resulting weight update rule is
\begin{equation}
    \w_{\mathrm{next}} = \argmax_{\w \in \Delta} \left( \eta \grad_r \cdot \w - d_{\mathrm{KL}}(\w,\w_{\mathrm{prev}})  \right),
\end{equation}
where $\grad_r=\grad(\w_{\mathrm{prev}})+\nabla r_\epsilon(\w_{\mathrm{prev}})$ and $r_\epsilon(\w)=-\lambda\sum_j\sqrt{w_j+\epsilon}$.
This can be rewritten as the following multiplicative update:
\begin{equation}
\w_{\mathrm{temp}} = \w_{\mathrm{prev}} \odot \exp \left( \eta \left[ \grad(\w_{\mathrm{prev}}) - \frac{\lambda}{2\sqrt{\w_{\mathrm{prev}} + \epsilon}} \right] \right),
\end{equation}
\begin{equation}\label{eq:renorm}
    \w_{\mathrm{next}} = \w_{\mathrm{temp}}/\| \w_{\mathrm{temp}} \|_1,
\end{equation}
where $\odot$ denotes elementwise multiplication. This base update can be combined with Nesterov acceleration (AMA). Note that we introduced a small $\epsilon \sim 10^{-12}$ to the half quasinorm for numerical stability, at the cost of introducing a small regularization bias. This penalty tends to exert stronger pressure on the weights than the $L_1$ norm would, leading to sparser representations. To choose the step size $\eta\in \reals_{\geq 0}$, a reasonable choice is $\sqrt{2 \ln n_p}/L$, where $L$ would be the Lipschitz constant if it existed; instead we set $L^{-1}=\mu$. Here, the data-fit term need not be Lipschitz continuous with respect to $L_2$, as one can instead consider relative smoothness with respect to the mirror map induced by the KL divergence (i.e., the negative entropy function)~\cite{lu_relatively_2018}.

Note that~\eqref{eq:renorm} plays the same role as~\eqref{eq:simplex_proj} in APGA but without sorting: they are applications of the proximal operator with respect to KL and $L_2$, respectively. In addition, the KL multiplicative update automatically preserves non-negativity of $\w$. AMA is thus cheaper per iteration. AMA outperforms APGA in the sparse case because its multiplicative structure aligns naturally with the half quasinorm, but is empirically slower in the pure MLE problem because irrelevant weights only shrink to zero asymptotically.

\begin{figure*}
    \centering
    \resizebox{0.99\textwidth}{!}{\input{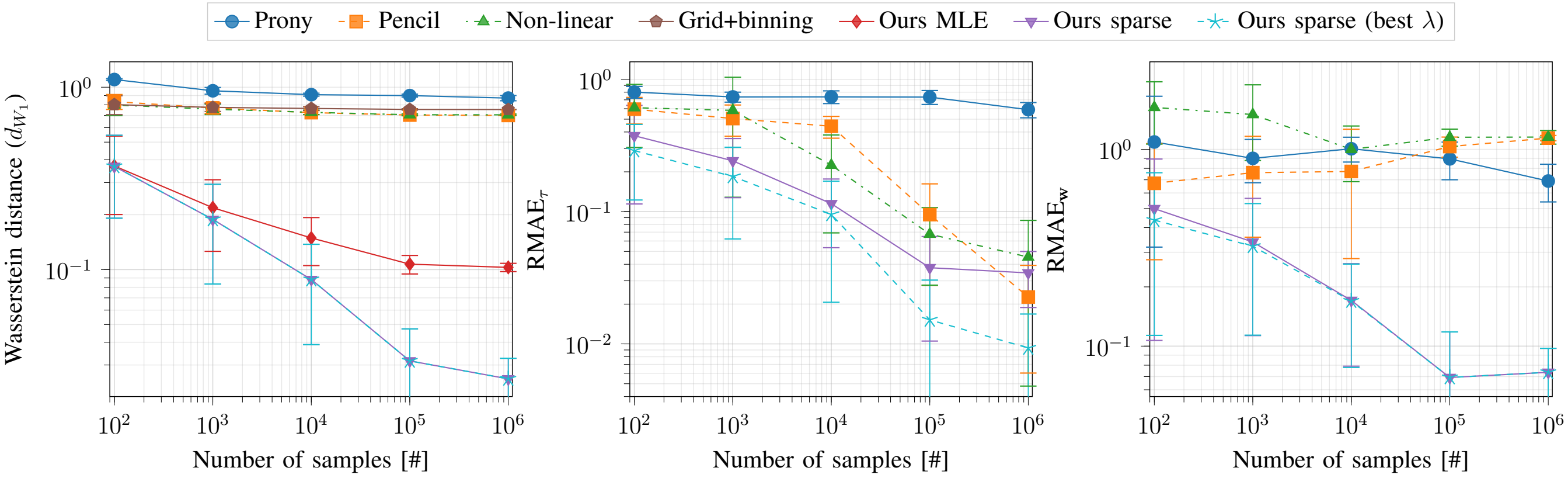}}
    \vspace{-10pt}
    \caption{\textbf{Comparison of performance metrics for extracting the mixture components by the different methods.} The methods that are purely on a grid are not shown in the RMAE figures.
    ``Ours sparse'' uses a fixed $\lambda$ across all sample sizes, whereas ``(best $\lambda$)'' chooses the $\lambda$ individually for each run.
    The standard deviations shown are taken over $21$ realizations each.
    }
    \label{fig:metrics}
\end{figure*}

\subsection{Algorithm}
We refer to the proposed reconstruction procedure as PASTIS, and summarize it in Algorithm~\ref{alg:pastis_algo}.

After initialization of the hyperparameters ($\sigma$, $t_l$, $t_r$, see Section~\ref{sec:clinicaldata}) and construction of the grid, the basis matrix $\mathbf{E}$ and normalization vector $\mathbf{a}$ are precomputed from the samples. The method then computes the MLE on the simplex using APGA, yielding a dense but stable estimate $\w^\star$. A sparse refinement $\w^\star_\lambda$ is obtained therefrom via MA with KL geometry and half-quasinorm regularization. Next, the regularization parameter is selected using the BIC, and the recovered lifescales and weights are mapped back to physical space $(\tilde{\vtau}^{\dagger,e}$, $\tilde{\tilde{\w}}^{\dagger,e})$. In the absence of censoring, the correction is omitted. Finally, the results can be visualized by evaluating the density~\eqref{eq:pdf_vector} at $\w^\star_\lambda$ and can be compared to the clustering of the MLE solution $\w^\star$. We quantify uncertainty using a non-parametric case bootstrap.

We use a logarithmic grid to provide uniform relative resolution across the lifetime range because the Fisher information (FI) of an isolated exponential is uniform in $\ln \tau$. Over an interval $[\tau_{\min},\tau_{\max}]$, we heuristically choose at least $ 2\ln\left(\tau_{\max}/\tau_{\min}\right) \left(\xi n_s /16 \chi\right)^{1/4}$ grid points, where $\chi$ is the log-likelihood-ratio threshold at the desired confidence level (e.g.\ $\chi\approx 12$ for $3$ sigmas) and $\xi\in[0,1]$ is the approximate weight of the component we want to resolve, diluted by the background and neighboring components ($\approx 0.04$ here).
The computation time per iteration scales linearly with both the number of samples and the number of grid points.

\begin{figure}
    \centering
    \resizebox{0.6\columnwidth}{!}{\input{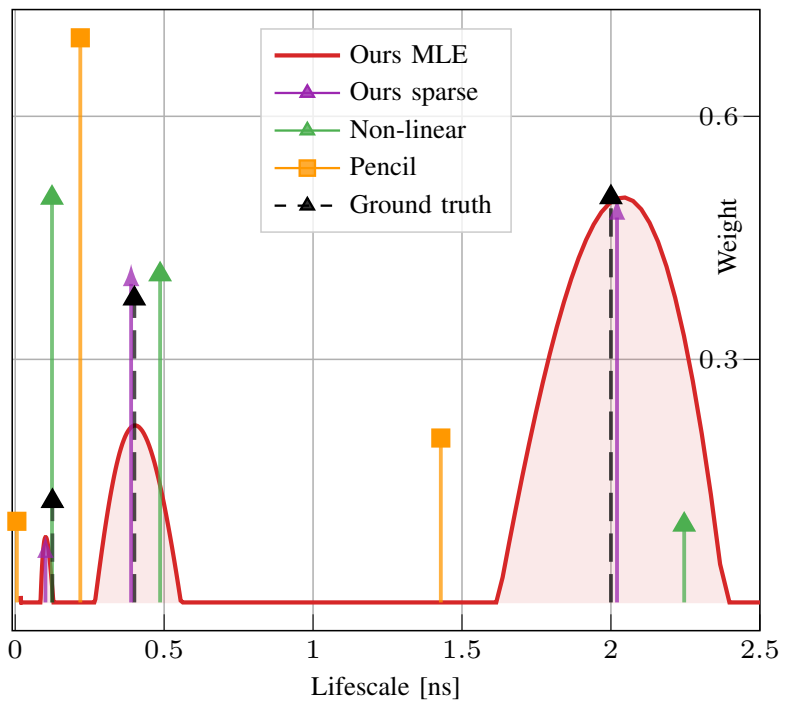}}
    \vspace{-10pt}
    \caption{\textbf{Example of reconstruction by the different methods.} Example of one of the $(\tilde{\vtau}^{\dagger,e}$, $\tilde{\tilde{\w}}^{\dagger,e})$ reconstructions for $n_s=10^4$ samples of Fig.~\ref{fig:metrics}. Prony and grid binning are omitted for visibility (out of scale).
    }
    \label{fig:comparison}
\end{figure}

\section{Simulated Experiments}

We generate synthetic lifetime measurements according to the proposed measurement model. First, the numbers of signal and background events are independently sampled from Poisson distributions with means proportional to their mixing weights. Signal lifetimes are then drawn from the corresponding exponential distributions, while background lifetimes are sampled uniformly over the observation window. All samples are pooled, randomly shuffled, and subjected to the survival filter with acceptance probability $\exp(-|t|/\tau_L)$. Surviving samples outside the observation window are discarded, after which additive Gaussian noise with standard deviation $\sigma\approx 0.17 \,\si{\nano\second}$ is applied. Finally, lifetimes are represented in float32.

Let $(\tilde{\vtau}^{g,e},\tilde{\tilde{\w}}^{g,e}):=(\tilde{\vtau}^{e},\tilde{\tilde{\w}}^{e})$ denote the ground-truth lifescales and branching ratios, and $(\tilde{\vtau}^{\dagger,e},\tilde{\tilde{\w}}^{\dagger,e})$ their estimates. As our primary metric, we use the one-dimensional Wasserstein-1 distance between the corresponding probability measures: $ d_{W_1} = \int_{0}^{\infty} |F_g(\tau) - F_\dagger(\tau)| \, \mathrm{d}\tau$, where $F_\bullet(\tau) = \sum_{k} (\tilde{\tilde{\w}}^{\bullet,e})_k  \mathds{1}_{\{ (\tilde{\vtau}^{\bullet,e})_k \leq \tau \}}$. Expressed in \si{\nano\second}, $d_{W_1}$ jointly measures discrepancies in both lifescales and weights, regardless of the number of recovered components. (Note that, being linear in the lifescale, it weights a given relative error more heavily for longer lifescales, thereby emphasizing the o-Ps component.) When the correct number of components is recovered, we additionally report the relative mean absolute errors (RMAE) $\text{RMAE}_{\bullet} =\frac{1}{n_g}\sum_{k=1}^{n_g} | (\bullet^{g,e})_k-(\bullet^{\dagger,e})_{k'}|/(\bullet^{g,e})_k$, where $\bullet$ stands for $\tilde{\vtau}$ or $\tilde{\tilde{\w}}$ and $k'$ denotes the optimal matching between ground-truth and estimated components (Hungarian algorithm).

\begin{figure*}
\includegraphics[width=\textwidth]{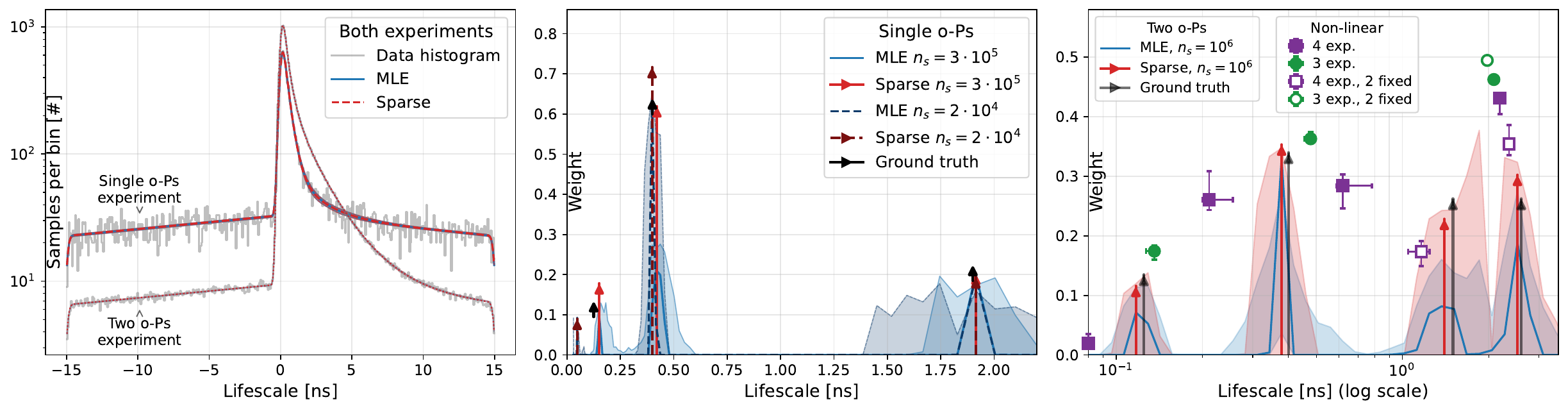}
\vspace{-20pt}
    \caption{\textbf{Example reconstruction under commercial PET scanner conditions.}  \textbf{Left.} Histogram and corresponding MLE and Sparse fits with 95\% bootstrap confidence bands for two experiments. Single o-Ps: physical lifescales $\tilde{\vtau}^e = [0.125, 0.4, 1.9]\,\si{\nano\second}$, branching ratios $\tilde{\tilde{\w}}^e = [0.135, 0.64, 0.225]$, algorithmic background fraction $w_b=0.82$, $\tau_L=41.2\,\si{\nano\second}$, $\sigma = 0.17\,\si{\nano\second}$. Two o-Ps: $ [0.125, 0.4, 1.5, 2.6]\,\si{\nano\second}$, $[0.135, 0.34, 0.2625, 0.2625]$, $w_b=0.41$, $\tau_L=41.2\,\si{\nano\second}$, $\sigma = 0.17\,\si{\nano\second}$. \textbf{Middle.} Reconstructions $(\tilde{\vtau}^{\dagger,e}$, $\tilde{\tilde{\w}}^{\dagger,e})$ for the single o-Ps scenario at two sample sizes. Confidence bands not shown for Sparse for visibility. Find non-linear comparison in Fig.~\ref{fig:scanmetsimus}. \textbf{Right.} Same for the two o-Ps scenario ($n_s = 10^6$); presented in log-scale, in which separations better reflect distinguishability challenges. Markers show the non-linear fit (constant background included) with $4$ (squares) or $3$ (circles) exponentials, all free (filled) or with p-Ps and DA fixed (open, fixed components not shown); median and 16--84\% range over $11$ realizations.
    }
    \label{fig:commsimus}
\end{figure*}

\begin{figure}
\centering
\includegraphics[width=0.7\columnwidth]{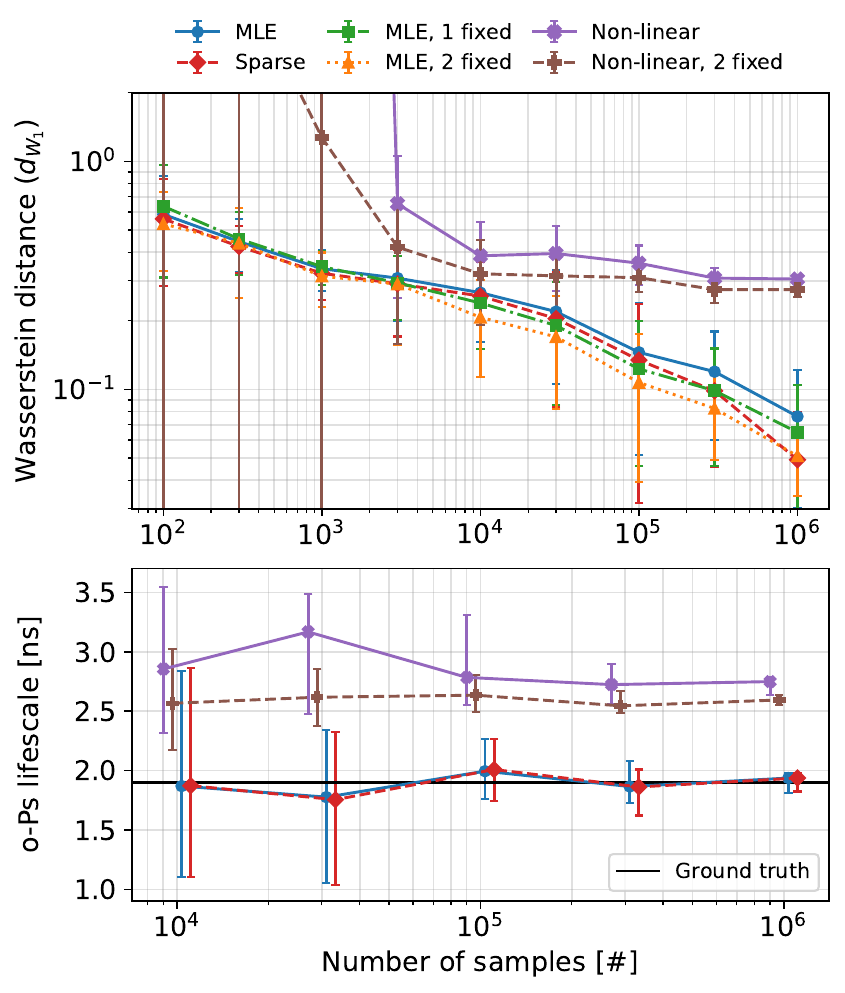}
    \vspace{-5pt}
    \caption{\textbf{Performance under commercial PET scanner conditions.} \textbf{Top.} $d_{W_1}$ (in \si{\nano\second}; over $21$ realizations) versus $n_s$ for the single o-Ps scenario of Fig.~\ref{fig:commsimus} comparing MLE, Sparse, MLE with the first one or two components fixed, and the non-linear fit (fixed-component variants scored with those components taken from the unconstrained fit). \textbf{Bottom.} Recovered o-Ps lifescale (median, 16--84\% range; $n_s \geq 10^4$).
    }
    \label{fig:scanmetsimus}
\end{figure}

\subsection{Lifescale Estimation: SotA Comparison}
To assess the proposed reconstruction separately from the measurement model, we first compare all methods on mixtures of pure exponential signals, in the absence of acquisition effects.
We benchmark against four baselines: Prony's method (a classical z-domain algebraic recovery)~\cite{stoica_spectral_2005}, the Matrix Pencil method (an SVD subspace estimator, more robust to noise)~\cite{hua_matrix_1990}, a gridded inversion of the binned histogram following~\cite{shibuya2022} but with our proposed logarithmic grid, and joint non-linear fitting of weights and lifescales under binning, which is the current standard~\cite{kirkegaard_positronfit_1974,kansy_microcomputer_1996,pascual-izarra2009,gu2019,dulski2020}. To mitigate the non-convexity of the latter, the optimization uses multi-particle annealed Adam (cosine learning-rate, Gaussian temperature).

Since these methods are designed only for a restricted subset of the full measurement model, we compare them with our approach on mixtures of pure exponential signals. We further evaluate under conditions intentionally favorable to the competing methods: three well-separated components (PALS-like lifescales $\tilde{\vtau}^e = [0.125, 0.4, 2.0]\,\si{\nano\second}$, weights $\tilde{\tilde{\w}}^e = [0.125, 0.375, 0.5]$) to reduce local-minima prevalence. Furthermore, we provide the exact number of underlying components to the competing methods, whereas our approach does not require this information, and its regularization parameter ($\lambda$) is not explicitly tuned. We also report the best performance obtained across several histogram binning strategies (uniform, square-root, Rice, and Freedman-Diaconis), which are not required by our method.

The quantitative results are shown in Fig.~\ref{fig:metrics}, with representative reconstructions provided in Fig.~\ref{fig:comparison}. The competing methods exhibit relatively large errors when estimating the smaller lifescales and in regimes with fewer samples, likely owing to the histogram binning. In terms of $d_{W_1}$, our method achieves the best performance across all sample sizes, with the additional sparsity refinement providing further improvement by reducing the amount of probability mass that must be transported. Prony's method is particularly sensitive to noise in the low-sample regime because of the instability of the underlying root-finding procedure. Since the $W_1$ distance jointly reflects errors in both mixing weights and lifescales, we also report the RMAEs to disentangle these effects. Although our method achieves the best overall performance according to both metrics, one competing method attains a slightly lower lifescale RMAE in the highest-sample regime ($10^6$ samples). This advantage disappears when adapting $\lambda$ according to BIC or CV (turquoise triangles). In general, most competing methods estimate component lifescales more accurately than weights, as reflected by their larger weight RMAE, likely due to being provided with the correct number of components.

\subsection{Lifescale Estimation under Commercial Scanner Conditions}
Having assessed the reconstruction independently of the measurement model, we now evaluate their combined performance on simulated data generated under the acquisition parameters characterized later in Section~\ref{sec:clinicaldata} (background, windowing, measurement noise). Fig.~\ref{fig:commsimus}-middle shows an example with a single o-Ps component. The scanner acquisition and dominant Laplacian background ($\tau_L=41.2\,\si{\nano\second}$, $w_b=0.82$) push the required sample size to $\sim 10^5$, well above the previous experiments (Fig.~\ref{fig:scanmetsimus}).

Resolving closely spaced o-Ps components is considerably more demanding. For example, approximately $10^6$ events were required before a $\tilde{\tau}^e_k=1.5\,\si{\nano\second}$ component could begin to be distinguished from a $\tilde{\tau}^e_k=2.6\,\si{\nano\second}$ component, even with approximately half the background level and a reduced direct-annihilation weight (Fig.~\ref{fig:commsimus}-right). This reflects the fact that distinguishability depends on the logarithmic separation between component lifescales, which is smaller for these two components than for the p-Ps/DA pair (lifescale ratios of $\approx 1.7$ versus $3.2$). In addition, censoring also shifts the observed lifescales non-negligibly. For example, a true $\tilde{\tau}^e_k=2.6\,\si{\nano\second}$ component would appear at $\tau^e_k\approx 2.45\,\si{\nano\second}$ if our correction were omitted.

In comparison, the non-linear fit with a constant background systematically overestimates the o-Ps lifescale in the single o-Ps scenario, even at high sample sizes and when fixing the first two components (Fig.~\ref{fig:scanmetsimus}). In the two o-Ps scenario, the non-linear fit also struggles to recover the underlying lifescales and branching ratios, even when provided with the correct number of components and under the smaller background (Fig.~\ref{fig:commsimus}-right). Note that a constant background is the common assumption in such fits~\cite{mercolli2026vivo}, although non-flat contributions have been acknowledged as an open issue.

We also evaluated fixing the first or first two components, as may be appropriate when lifescales are known a priori; a more justified assumption for p-Ps (material-independent) than for direct annihilation.
Fixing the first component provided limited improvement, likely due to measurement noise, whereas fixing the first two components yielded a more substantial improvement. Moreover, while imposing sparsity reduces $d_{W_1}$, it does so by favoring a simpler representation that may obscure unresolved heterogeneity or uncertainty. Indeed, intrinsic widths below the resolution limit that guides the grid choice are absorbed into single components.

To investigate this further, we assess the uncertainty of the estimates using bootstrapping (Fig.~\ref{fig:commsimus}). This is because FI-based intervals (diagonal, pseudoinverse, and truncated) deviated from the bootstrap distribution in our experiments---likely because of the near-singularity of the associated FI matrix.
Interestingly, the bootstrap uncertainty associated with o-Ps is larger than for the others, and so is the width of its MLE peak. In the two-peak experiment, both the bootstrap and the MLE spread mass across the interval between the two true o-Ps lifescales, which is consistent with the local curvature of the log-likelihood being flatter along the merge direction near the optimum. Since the ground truth lifescales are discrete, this suggests that the width of the MLE reconstruction may signal uncertainty about components that the data cannot identify.
We therefore recommend interpreting the sparse reconstruction alongside the MLE.

\begin{figure*}
    \centering
    \includegraphics[width=0.92\textwidth]{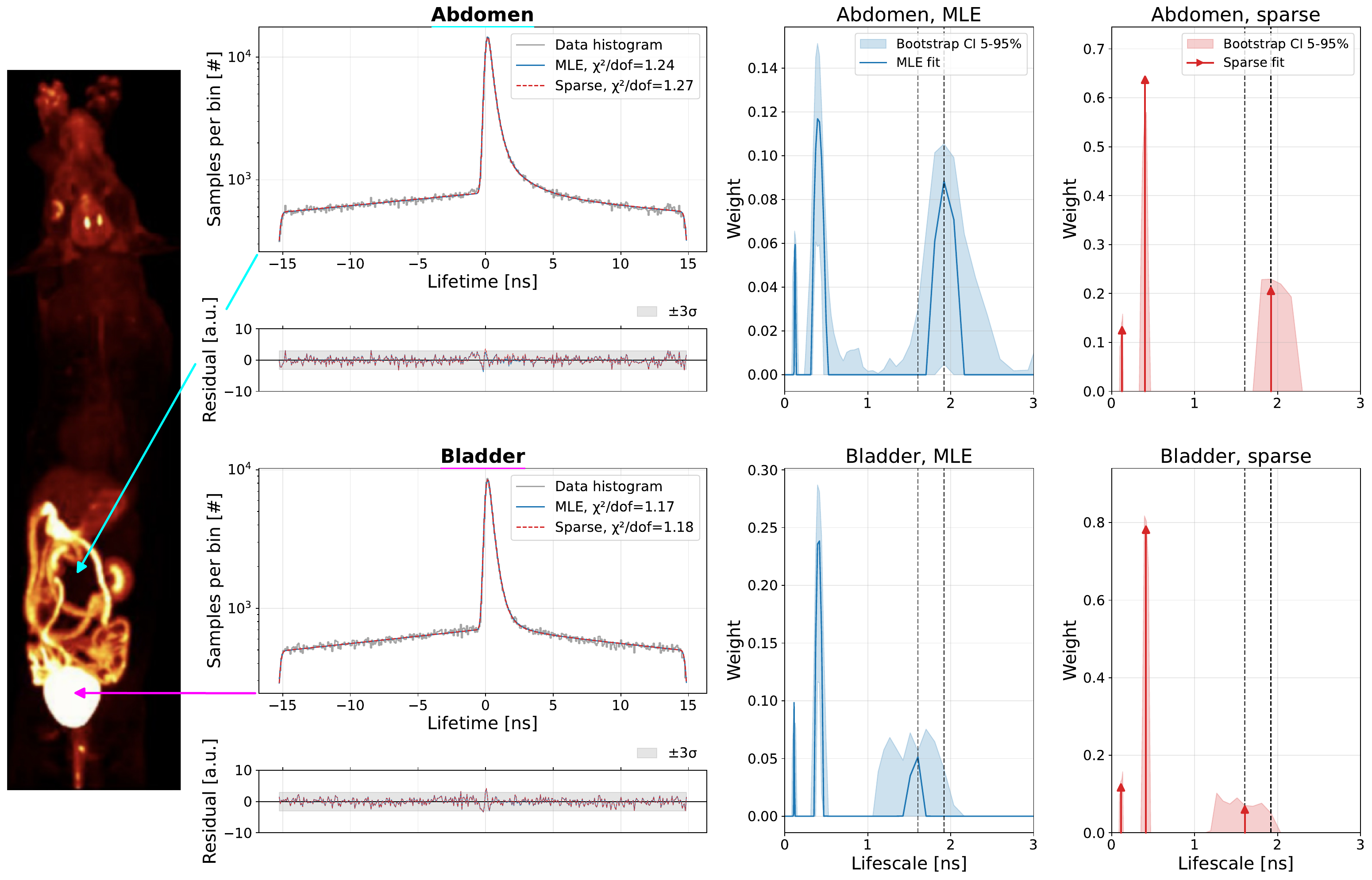}
    \vspace{-12pt}
    \caption{\textbf{Positron lifetime spectra and reconstructed lifescale distributions for two anatomical regions.} \textbf{Leftmost:} dorsal PET image of $^{44}\mathrm{Sc}$-FAPI-04 in a canine patient (male Staffordshire, 8 years, $20.2\,\si{\kilo\gram}$, under general anaesthesia, scanned for sarcoma staging).
    \textbf{Top row:} abdomen (418,153 samples). \textbf{Bottom row:} bladder (317,612 samples). Total 3-photon samples: 13,413,085. \textbf{Histogram panels:} the measured lifetime histogram with the MLE and sparse fits overlaid; the $\chi^2$/dof of each fit is reported in the legend. Below each histogram is the Pearson residual $(\text{obs}-\text{exp})/\sqrt{\text{exp}}$ in units of Poisson $\sigma$, with the $\pm 3\sigma$ band shaded in grey. \textbf{Middle panels:} MLE recovery $(\tilde{\vtau}^{\dagger,e}$, $\tilde{\tilde{\w}}^{\dagger,e})$ of physical lifescales with the 5–95\% non-parametric bootstrap confidence band ($K=100$ resamples) shaded around the point fit. \textbf{Right panels:} Same as middle but for the sparse recovery. Dashed black vertical lines indicate the argmax lifescale of the o-Ps component for each of the four (organ, method) combinations to help visual comparison. Table~\ref{table} instead reports weight-averaged peak lifescales (mean $\pm$ std over bootstrap replicates).}
    \label{fig:data}
\end{figure*}

\section{Clinical Experiments}\label{sec:clinicaldata}
We acquired data for this study with an unmodified second-generation Discovery MI PET/CT scanner (6-ring Gen2 DMI, singles-mode) following a routine clinical protocol. The dataset consists of a $10\,\si{\minute}$ scan of a canine patient, acquired $90\,\si{\minute}$ after injection with $38.2\,\si{\mega \becquerel}$ of $^{44}\mathrm{Sc}$-FAPI-04 radiotracer~\cite{lindner_development_2018,vandermeulen_cyclotron_2015}, yielding approximately $10^7$ registered three-photon events after coincidence assignment.

For each three-photon event we compute the lifetime as follows. Photon timestamps are first energy-corrected. The annihilation point is reconstructed by TOF from the two antiparallel photons, and the lifetime is the difference between the reconstructed emission time of the prompt photon (inferred TOF-like from its detector timestamp) and the reconstructed timestamp for the annihilation. Events are then assigned to anatomical regions by TOF position; we focus on the abdomen ($\sim 4\cdot 10^5$ events) and bladder ($\sim 3\cdot 10^5$ events), where o-Ps lifetimes are expected to differ substantially.
Next, we determine the scanner-specific parameters of the measurement model.

\paragraph{Lifetime resolution}
The measured coincidence TOF FWHM for our 6-ring Gen2 DMI is $0.3896\,\si{\nano\second}$~\cite{zeimpekis2022}. Under Gaussian timing, this gives a coincidence $\sigma_\text{TOF}=\mathrm{FWHM}/(2\sqrt{2\ln 2})\approx 0.165\,\si{\nano\second}$, and assuming identical independent detectors, a per-detector $\sigma_s=\sigma_\text{TOF}/\sqrt{2}\approx 0.117\,\si{\nano\second}$.
Propagating through the lifetime calculation, we derive (see Appendix~\ref{sec:comp_lifetime})
\begin{equation}\label{eq:stdev_lifetime}
    \sigma = \sigma_s \sqrt{\frac{3+\cos^2(\theta)}{2}},
\end{equation}
where $\theta$ is the angle between the line joining the two detectors that registered the collinear photons and the line joining the detector that registered the prompt photon and the reconstructed annihilation point. Since $\sigma/\sigma_s \in [\sqrt{1.5},\sqrt{2}]$ and events for which $\theta \approx 90^\circ$ are less likely to be detected due to the increased probability of escaping the scanner, the ratio is expected to be closer to $\sqrt{2}$. Therefore, $\sigma \approx \sigma_\text{TOF}$.

\paragraph{Windowing}
Coincidences are processed within a timing window of $15\,\si{\nano\second}$. Fitting the two tails of the binned data yields a lifetime window $[t_l,t_r]=[-15.3, 14.9]\,\si{\nano\second}$. Importantly, all samples are slightly offset from the nominal zero (by $\sim 0.02\,\si{\nano\second}$, likely due to the energy correction). Unlike the other parameters, we estimate it by maximizing the MLE log-likelihood over a small set of candidates.

\paragraph{Laplacian and background}
The Laplacian lifetime parameter $\tau_L \approx 41.2\,\si{\nano\second}$ is estimated from the left tail of the binned distribution and used to define the Laplacian parameter grid. Regardless of where in the acquisition and processing chain the censoring arises, its signature is thus directly observable in the data. The corresponding background weight $w_b \approx 0.82$ is then computed and used for initialization.

\begin{table*}
\centering
\caption{Estimated lifescales from clinical data at different anatomical regions (mean $\pm$ std). Components are identified by lifescale: p-Ps below $0.25\,\si{\nano\second}$, DA within $0.25$--$1\,\si{\nano\second}$, and o-Ps above $1\,\si{\nano\second}$.}
\label{table}
\label{tab:boot_logspace}
\resizebox{0.85\textwidth}{!}{%
\begin{tabular}{l l c c c c c c}
\toprule
 &  & \multicolumn{3}{c}{Abdomen} & \multicolumn{3}{c}{Bladder} \\
\cmidrule(lr){3-5} \cmidrule(lr){6-8}
Method & Component & Lifescale [ns] & Weight & Uncorrected
[ns] & Lifescale [ns] & Weight & Uncorrected [ns] \\
\midrule
\multirow{3}{*}{MLE}
 & o-Ps & $1.952 \pm 0.112$ & $0.219 \pm 0.015$ & $1.864$ & $1.552 \pm 0.253$ & $0.090 \pm 0.020$ & $1.496$ \\
 & DA   & $0.408 \pm 0.017$ & $0.644 \pm 0.025$ & $0.404$ & $0.406 \pm 0.014$ & $0.783 \pm 0.019$ & $0.402$ \\
 & p-Ps & $0.121 \pm 0.016$ & $0.137 \pm 0.025$ & $0.120$ & $0.112 \pm 0.013$ & $0.127 \pm 0.019$ & $0.112$ \\
\midrule
\multirow{3}{*}{Sparse}
 & o-Ps & $1.949 \pm 0.155$ & $0.219 \pm 0.015$ & $1.861$ & $1.556 \pm 0.248$ & $0.084 \pm 0.023$ & $1.499$ \\
 & DA   & $0.396 \pm 0.022$ & $0.659 \pm 0.030$ & $0.393$ & $0.406 \pm 0.016$ & $0.790 \pm 0.019$ & $0.402$ \\
 & p-Ps & $0.118 \pm 0.014$ & $0.123 \pm 0.036$ & $0.117$ & $0.112 \pm 0.013$ & $0.126 \pm 0.021$ & $0.112$ \\
\bottomrule
\end{tabular}
}
\end{table*}

\paragraph{Quantization} Among the three-photon events in the abdomen, $99.8\%$ have unique lifetime values while only $0.2\%$ share a value with one other event; no value occurs more than twice. Repeated values are rarer in smaller regions. To quantify residual quantization, we examine consecutive differences in the sorted lifetime vector $\mathbf{t}$. The histogram reveals a step size consistent with the mantissa of a float32 representation, indicating that the observed quantization arises from numerical precision rather than system-clock or detector-position discretization and supporting our continuous approach.

\subsection{Lifescale Estimation on Clinical Data}
With all acquisition-specific parameters estimated, we apply our MLE and sparse-MLE estimation algorithms to the segmented three-photon events from the abdomen and bladder regions of our in vivo dog scan. We do not fix any lifescales, we only define a logarithmic grid over the lifescale range $[0.01, 3]\,\si{\nano\second}$, using $100$ points (Fig.~\ref{fig:data}). The run time is approximately $2\,\si{\second}$ ($800$ iterations) for each fit of around $4\cdot 10^5$ samples (Tesla V100-SXM2-32GB). (Note that, since the runtime scales linearly with the number of samples, spatially partitioning the samples introduces no extra cost per iteration.)

As shown in Fig.~\ref{fig:data}, both models provide good fits to the data, with reduced (by degrees of freedom) $\chi^2$ values close to $1$. The Poisson residuals are largely uncorrelated and remain within approximately $\pm 3\sigma$ of the expected fluctuations. Visually, the models reproduce the relevant features of the distributions while effectively capturing the underlying structure beyond the noise shown in the histogram representation. The sample-based formulation avoids the issues associated with histogram bins near zero. The Laplacian background component remained at the measured reference values, with near-zero weights assigned to the other components. To further test this assumption, we considered models with different numbers of Laplacians and found that a single Laplacian component fits the data as well as models with two, three, or four components (e.g., reduced $\chi^2$ of $1.25$ versus $1.24$), supporting the single-background assumption.

In terms of the estimated lifescales in the ILT domain, both the MLE and sparse-MLE produced similarly informative results (Fig.~\ref{fig:data}), resolving three distinct and well-separated peaks on the logarithmic grid, corresponding to p-Ps, DA, and o-Ps. Quantitative estimates of these peaks (physical, i.e.\ $\tilde{\tau}$ hereafter) are summarized in Table~\ref{table}. Consistent with the literature, the p-Ps component stayed close to the $0.125\,\si{\nano\second}$ reference value across all four cases (two anatomical regions times two estimation methods). Likewise, the direct-annihilation component exhibited little variation between the anatomical regions and was consistent with the $0.38$--$0.42\,\si{\nano\second}$ range reported in the literature. Lastly, the o-Ps
lifescales differ between the two regions (Table~\ref{table}):
$1.55\pm0.25\,\si{\nano\second}$ in the bladder versus $1.95\pm0.11\,\si{\nano\second}$ in the
abdomen. Within the reported uncertainties, the bladder estimate is consistent with aqueous environments (pure water yielding $1.8\,\si{\nano\second}$ at $20\,^{\circ}\mathrm{C}$ with the lifetime decreasing toward body temperature~\cite{kotera2005}), while the abdomen estimate is consistent with soft tissue, lying below adipose tissue
($\sim 2.6\,\si{\nano\second}$~\cite{moskal2021}) and within the range expected for muscle ($\sim 2\,\si{\nano\second}$~\cite{avachat2024ortho}), which agrees with the low body-fat content of the canine patient. These comparisons are approximate given the coarse TOF-based regions and, for the bladder, iodinated contrast in the urine. Note that these literature values were themselves obtained with the non-linear approach and fixed components. On our data, a conventional non-linear fit of a single free exponential (Gaussian blur, constant background, fixed p-Ps and DA) yields o-Ps lifescales of $2.64\pm 0.06\,\si{\nano\second}$ in the abdomen and $3.78\pm 0.19\,\si{\nano\second}$ in the bladder, which inverts the order and puts urine at twice the water value with tight error bars ($\chi^2/\mathrm{dof}$ of $1.5$--$2.1$). Setting all components free lengthens o-Ps by a further $0.3$ and $0.6\,\si{\nano\second}$, respectively, and shortens p-Ps to around $0.055\,\si{\nano\second}$. (Note that such free fits have failed to converge on other clinical data~\cite{mercolli2026vivo}.) This overestimation matches the one observed in simulation under the same conditions (Fig.~\ref{fig:scanmetsimus}).

In our reconstruction, the difference between regions thus appears predominantly through the o-Ps component, as predicted by the underlying physics. While the DA and p-Ps lifescales barely differ across regions, the o-Ps lifescale is $0.40\pm0.28\,\si{\nano\second}$ longer in the abdomen than in the bladder (positive in $92\%$ of bootstrap resamples), and its weight more than twice as large ($0.219\pm0.015$ vs.\ $0.090\pm0.020$). This suggests that PALS on an unmodified standard-FOV commercial scanner can already resolve differences in regional lifetime distributions in vivo from a $10\,\si{\minute}$ scan within a routine protocol. While promising for tissue characterization~\cite{shibuya2020,moskal2021,huang2025}, establishing the biological origin of these differences requires further investigation.

Finally, Table~\ref{table} also shows that the effect of neglecting the censoring correction is more pronounced for longer lifescales. Specifically, while the correction amounts to about $1\%$ or less for p-Ps and DA, it amounts to approximately $4\%$ for o-Ps. In the abdomen, this corresponds to a difference of $88\,\si{\pico\second}$, comparable to the FI bound of $92\,\si{\pico\second}$. Unlike statistical uncertainty, this systematic bias does not vanish with increasing sample size.

Consistent with the simulations, the o-Ps component carries the broadest MLE peak and the largest bootstrap uncertainty in the real data. Its bootstrap standard deviations lie above the FI bound (o-Ps: $112$ versus $92\,\si{\pico\second}$ in the
abdomen, $253$ versus $235\,\si{\pico\second}$ in the bladder), suggesting that the precision is predominantly information-limited. Genuine
tissue heterogeneity may also contribute to the spread, although the BIC prefers the single-lifescale sparse solution.

\section{Conclusion and Discussion}

We introduced a sparse ILT framework for general spectroscopy that leverages continuous maximum-likelihood density estimation to avoid histogram binning and a priori assumptions on the number of lifetime components. Through sparsity promotion and gridded optimization, the formulation yields a substantially better-behaved optimization problem than direct nonlinear mixture fitting while automatically identifying physically relevant components. Our PASTIS implementation supports non-PET and even non-PALS applications through configurable modeling components (windowing, censoring, noise, which affect other sensing and imaging problems) and optional fixing of lifescales.

More broadly, treating discretization as a computational representation of the latent lifetime density---rather than as an approximation of the observations themselves---provides a flexible and scalable alternative to explicit parametric fitting for problems involving mixtures of exponential processes.
A related observation is that the width of the MLE peak appears to reflect the identifiability uncertainty of the corresponding component, as governed by the local curvature of the log-likelihood (equivalently, the FI) and tested via bootstrap confidence intervals, suggesting that it may provide additional information about the precision of the parameter estimate beyond that conveyed by the sparse reconstruction alone. Furthermore, these observations highlight the need for caution when imposing a fixed number of components: point estimates may behave unpredictably as misfit gets absorbed into the retained components.

A key trade-off of the continuous formulation is the need for a sufficiently complete physical and measurement model. However, this modeling effort is precisely what enables robustness in low-count and clinically realistic PET settings, where coincidence noise, detector effects, and heavy-tailed statistics become significant. For example, ignoring survival-induced censoring non-linearly biases the recovered lifescales (more strongly for longer lifescales). In this context, our results provide an initial demonstration of the feasibility of augmenting
already-installed, standard-FOV commercial PET scanners with lifetime spectroscopy capabilities, potentially opening the door to alternative diagnostic applications. Establishing the biological significance of the observed differences in lifescales will require further studies with larger cohorts and independent measurements of tissue properties.

Future work
will consider spatial regularization across voxels to support 3D PET lifetime-spectroscopy reconstructions.

\appendices

\section{Analysis of Concavity of the Log-Likelihood}
\label{sec:concavity}

The action of the Hessian on a vector $\mathbf{v}$ is
\begin{equation}
\mathbf{v}^\intercal\mathcal{H}(\w)[\mathbf{v}]
=-\sum_{k=1}^{n_s}x_k^2+n_sa^2,
\label{eq:hessian-action}
\end{equation}
where $x_k=x(t_k)=\frac{\mathbf{v}\cdot\p_k}
{\w\cdot\p_k}$ is the relative projection of the
sample, with $\p_k=\p_{w,g}^{e,l}(t_k;\boldsymbol{\tau})$
for simplicity of notation, and where we define an
area ratio $a=\frac{\mathbf{v}\cdot\a}{\w\cdot\a}$.

We start by rewriting~\eqref{eq:hessian-action} as
\begin{equation}
\frac{1}{n_s}\mathbf{v}^\intercal\mathcal{H}(\w)\mathbf{v}
=-\left(\frac{1}{n_s}\sum_{k=1}^{n_s}x_k^2-\bar{x}^2\right)
+(a^2-\bar{x}^2),
\label{eq:hessian-variance}
\end{equation}
where $\bar{x}=\frac{1}{n_s}\sum_{k=1}^{n_s}x_k$,
and divide the analysis of the concavity into several
cases. Notice that~\eqref{eq:hessian-variance} divides
the Hessian action into the sum of two terms: the
negative sample variance (equal to
$-\frac{1}{n_s}\sum_{k=1}^{n_s}(x_k-\bar{x})^2$),
and some residual.

\paragraph{For no window}
In this case, $-t_l,t_r\to\infty$,
$\a=\mathbf{1}_{n_p}$, $\w\cdot\a=1$, and
$\ln(\w\cdot\a)=0$; meaning that the $n_sa^2$ term
is never there to begin with on the simplex.
The Hessian action thus only has the negative terms
$-\sum_{k=1}^{n_s}x_k^2$ making the loglikelihood
concave. In addition, we have strict concavity because
$\mathbf{P}$ has full column rank (assuming no
repetitions in $\boldsymbol{\tau}$ and that the samples
span the basis). Specifically,
$\mathbf{v}^\intercal\mathcal{H}(\w)\mathbf{v}=0$ implies
$x_k=0$ for all $k$, which is only true for
$\mathbf{v}=\mathbf{0}_{n_p}$.

\paragraph{Around the true weights}
In this case, we will show strict concavity around
the true weights in a probabilistic sense. The proof
is based on the fact that, as the number of samples
grows, the first term in~\eqref{eq:hessian-variance}
tends to the negative variance, whereas the residual
term tends to 0 at the true weights $\w$. The residual
vanishes because $\bar{x}\xrightarrow{p}a$. This can
be seen in the expectation
$\mathbb{E}[x]=\int_t x(t)p(t)=
\int_t\frac{\mathbf{v}\cdot\p(t)}{\w\cdot\p(t)}
\frac{\w\cdot\p(t)}{\w\cdot\a}=
\frac{\mathbf{v}\cdot\a}{\w\cdot\a}=a$,
where we recall that $p(t)$ is the original pdf.
Note that $\bar{x}-a$ scales as $O_p(n_s^{-1/2})$
while the variance term is $O_p(1)$.

Assuming linear independence of the basis functions
almost everywhere on the support of $p(t)$, we have
that the variance is 0 iff $x(t)=\mathbb{E}[x]$
almost surely. This restricts the possibilities to
$\mathbf{v}\propto\w$. If we now consider that any
movement $\mathbf{v}$ in the simplex must be such
that $\mathbf{v}\cdot\mathbf{1}_{n_p}=0$, we get
$\mathbf{v}=\mathbf{0}_{n_p}$. This implies that the
expected Hessian is negative definite on the simplex
at the true weights. For a fixed grid and independent
samples, assuming that the ratios
$p_j(t)/(\w\cdot\p(t))$ are uniformly bounded in a
neighborhood of the true weights, continuity and the
uniform law of large numbers then imply strict
concavity in a neighborhood of the true weights
with probability approaching 1 as $n_s$ grows.

\paragraph{Everywhere}
In this case, we will show strict pseudoconcavity
for the entire loglikelihood. For any two weights
$\w,\mathbf{z}$ in the simplex, using the inequality
$\ln(x)\leq x-1$, we have
\begin{align}
\ell(\mathbf{z})-\ell(\w)
&=\sum_{k=1}^{n_s}\ln\left(
\frac{(\mathbf{z}\cdot\p_k)(\w\cdot\a)}
     {(\w\cdot\p_k)(\mathbf{z}\cdot\a)}
\right)\nonumber\\
&\leq\sum_{k=1}^{n_s}\left(
\frac{(\mathbf{z}\cdot\p_k)(\w\cdot\a)}
     {(\w\cdot\p_k)(\mathbf{z}\cdot\a)}
-1\right)\nonumber\\
&=\frac{\w\cdot\a}{\mathbf{z}\cdot\a}
\mathbf{g}(\w)\cdot(\mathbf{z}-\w),
\label{eq:pseudoconcavity}
\end{align}
where $\frac{\w\cdot\a}{\mathbf{z}\cdot\a}>0$ because
the areas $\a$ are positive.
Since $\mathbf{P}$ has full column rank,
equality holds iff $\mathbf{z}\propto\w$. Since both
weights are in the simplex, we get $\mathbf{z}=\w$.
This means that, for $\mathbf{z}\neq\w$,
$\ell(\mathbf{z})\geq\ell(\w)$ implies
$\mathbf{g}(\w)\cdot(\mathbf{z}-\w)>0$, proving strict
pseudoconcavity. In particular, at stationary points
(i.e., points that satisfy the first-order optimality
conditions on the simplex),
we have $\mathbf{g}(\w)\cdot(\mathbf{z}-\w)\leq0$
for all $\mathbf{z}$ in the simplex. This implies
that the stationary points are strict global maxima
in the simplex.

\paragraph{Alternative}
Note that with the change of variables
$q_j=w_ja_j/(\w\cdot\a)$ and the normalization
$D_{k,j}=P_{k,j}/a_j$, the loglikelihood becomes
\begin{equation}
\ell(\mathbf{q})=\mathbf{1}_{n_s}\cdot
\ln\circ(\mathbf{D}\mathbf{q}),
\end{equation}
which is directly concave and strictly so under the same rank assumption as before. This yields an equivalent convex optimization problem on the simplex, with inverse transformation
$\w=(\mathbf{q}\oslash\a)/\|\mathbf{q}\oslash\a\|_1$.
Physically, the weights $\mathbf{q}$ correspond to the mixture proportions after windowing. However, we favor the original parameterization because it allows us to impose the sparsity prior directly on the mixture weights before windowing.

\section{Stable Implementation}\label{sec:stable}
\subsection{Stable Exponent-Based Implementation of the Gradient and of the System's Forward}\label{sec:stable_matrix}
We construct the matrix of exponents $\mathbf{E}$ by leveraging the Log-Sum-Exp $\mathrm{LSE}^+(\z)=\ln(\sum_k e^{z_k})$, which is implemented efficiently in modern libraries due to its relevance for machine learning (e.g., RealSoftMax). To do so, we begin by defining the logarithm of the windowed EMG as
\begin{equation}
\rho(t; \tau, t_r) = \mathrm{LSE}^-\left( (\ln p_g^e(t, \tau), \ln p_g^e(t - t_r, \tau) - \frac{t_r}{\tau} )\right),
\end{equation}
where the function $\ln p_g^e(t; \tau)$ is implemented as per Appendix~\ref{sec:stable_log} for stability; and where $\mathrm{LSE}^-$ stands for the subtraction, which we compute as $\mathrm{LSE}^-((z_1,z_2))=\ln(e^{z_1}-e^{z_2})=z_1+\ln(1-e^{z_2-z_1})=z_1+\mathrm{ln1mexp}(z_2-z_1)$.

With this expression, we can then compute the exponential
\begin{equation}
\mathbf{E}^{e}_{i,j} = \rho(t_i; \tau_j, t_r)
\end{equation}
and Laplacian
\begin{equation}
   \mathbf{E}^{l}_{i,j} = \mathrm{LSE}^+ \left( (\rho(-t_i, \tau_j^l, |t_l|) - \ln 2, \rho(t_i, \tau_j^l, t_r) - \ln 2 )\right)
\end{equation}
parts in order to build
\begin{equation}
\mathbf{E} = [ \mathbf{E}^{e} \mid \mathbf{E}^{l} ]
\end{equation}
by concatenation along the columns.

The exponent matrix $\mathbf{E}$ only has to be computed once. We now show how to use it to compute the values required at each iteration of the algorithm. To this end, we define the probability ratio matrix
$$\mathbf{M}_\w = \exp \circ(\mathbf{E} - \v_\w \otimes \mathbf{1}_{n_p}^\intercal),$$
which we compute (at each iteration) from the vector
$$(\v_\w)_k = \text{LSE}^+((\mathbf{E} + \mathbf{1}_{n_s} \otimes (\ln \w)^\intercal)_{k, \cdot})$$
of total log-probabilities per sample, where the LSE is applied along the column axis $\cdot$. (Note that $\mathbf{M} \cdot \text{diag}(\w)$ would be a responsibility matrix.)

From these elements, we can compute the gradient and the diagonal of the Hessian by taking the mean over the sample dimension:
\begin{equation}
\grad(\w) =  \mathbf{M}^\intercal_\w \hat{\mathbf{1}}_{n_s}- \frac{\a} {\a \cdot \w},
\end{equation}
\begin{equation}
\mathbf{h}(\w)  =  - (\mathbf{M}^{\circ 2}_\w)^\intercal \hat{\mathbf{1}}_{n_s} + \frac{\a^{\circ 2}}{(\w \cdot \a)^2}
\end{equation}
And similarly,
\begin{equation}
\logl(\w) =  \hat{\mathbf{1}}_{n_s} \cdot \v_\w  -  \ln \left( \a \cdot \w  \right).
\end{equation}

\subsection{Numerically Stable Logarithm of the Convolved Density}\label{sec:stable_log}
To improve the numerical stability of our computations with exponentials and logarithms, we take the following approach. From~\eqref{eq:pg}, we have
\begin{equation}
\ln(p^e_g(t;\tau)) = \ln\left(\frac{1}{2\tau}\right) + \frac{\sigma^2}{2\tau^2} - \frac{t}{\tau} + \ln(\text{erfc}(z)),
\end{equation}
where $z=\frac{\sigma^2/\tau - t}{\sqrt{2}\sigma}$. For $z \gg 1$, we can take $\ln(\text{erfc}(z)) = -z^2 + \ln(\text{erfcx}(z))$, where $\text{erfcx}(z) = e^{z^2}\text{erfc}(z)$, to further improve stability. This leads to
\begin{align}\label{eq:log_split}
    \ln(p^e_g(t;\tau)) ={}& -\ln(2\tau) + \frac{\sigma^2}{2\tau^2} - \frac{t}{\tau} \nonumber \\
    &+ \begin{cases} \ln(\text{erfc}(z)) & \text{if } z < z_\mathrm{th} \\ -z^2 + \ln(\text{erfcx}(z)) & \text{if } z \ge z_\mathrm{th} \end{cases}
\end{align}
for some threshold $z_\mathrm{th}=5$. We use~\eqref{eq:log_split} for our computations.

\section{Computation of the Lifetime}\label{sec:comp_lifetime}
Let $t_1$,$t_2$ be the measured time of arrival of the two detected collinear photons, and $\x_1$, $\x_2$ the positions of the respective detectors. Let $t_N$ and $\x_N$ be the equivalent variables for the instant nuclear gamma that we use as a reference in $^{44} \mathrm{Sc}$-based radiotracers. We now explain how to compute the lifetimes from these measurements, a fairly standard procedure, so that we can later compute their standard deviation.

We first compute the midpoint
\begin{equation}
    \x_{\overline{1,2}}=\frac{\x_1+\x_2}{2}
\end{equation}
and the shift
\begin{equation}
    \delta_a =\frac{c(t_2-t_1)}{2}
\end{equation}
so that we can derive the annihilation point
\begin{equation}
    \x_a = \x_{\overline{1,2}} - \delta_a \hat{\mathbf u},
\end{equation}
where $\hat{\mathbf u}=(\mathbf x_2-\mathbf x_1)/|\mathbf x_2-\mathbf x_1|$.

The annihilation happens at some time
\begin{equation}
    t_a = t_2 - \frac{\| \x_2-\x_a\|_2}{c}
\end{equation}
or
\begin{equation}
    t_a = \frac{t_2+t_1}{2}-\frac{\|\x_2-\x_1 \|_2}{2c}.
\end{equation}
Using these intermediate quantities, we can then compute the lifetime of the positron as the time between its formation and its annihilation:
\begin{equation}
    t = t_a - t_{\beta^+},
\end{equation}
where
\begin{equation}
     t_{\beta^+} = t_N - \frac{\| \x_N-\x_a\|_2}{c}
\end{equation}
is the time at which the $\beta^+$ decay emits the nuclear gamma and forms the positron.

\subsection{Standard Deviation of the Lifetime}
Let $\sigma_s$ denote the standard deviation of the scanner timing measurements, which often exhibit Gaussian noise, particularly for LYSO scintillators with a single light component as the scanner above. To derive the standard deviation $\sigma$ of the lifetimes we consider the expression
\begin{equation*}
    t = t_a -t_N + \frac{\| \x_N-\x_a\|_2}{c}.
\end{equation*}
The standard deviations of each term are  $\sigma_{t_N}=\sigma_s$, $\sigma_{t_a}=\sigma_s/\sqrt{2}$, and
\begin{equation*}
\sigma_{\| \x_N-\x_a\|_2/c}= \sigma_s |\cos(\theta)|/\sqrt{2}
\end{equation*}
(because $\sigma_{\delta_a}=\sigma_s c/\sqrt{2}$ and $\partial_{\x_a} \| \x_N-\x_a\|_2=-\cos(\theta)$), where $\cos(\theta)=(\x_2-\x_1)\cdot(\x_N-\x_a)/(\|x_1-x_2 \|_2\|x_N-x_a \|_2)$.

The standard deviation of the lifetimes is then the quadratic sum
\begin{equation}%
    \sigma = \sigma_s \sqrt{\frac{3+\cos^2(\theta)}{2}}
\end{equation}
of the three terms, meaning that $\sigma/\sigma_s \in [\sqrt{1.5},\sqrt{2}]$ with a mean $\frac{1}{2\pi}\int_0^{2\pi} \frac{\sigma(\theta)}{\sigma_s} \, \mathrm{d}\theta \approx \sqrt{1.75}$.

Note that the standard deviation is minimal at $90^\circ$ because positioning mistakes along the line of response barely change the distances when the $\beta^+$ trajectory is perpendicular. However, one could expect that (even if the angular distribution were uniform) events at $90^\circ$ are less common, since they have a higher probability of escaping undetected through the scanner’s blind zone. This should therefore push the effective mean standard deviation towards $\sqrt{2}$.

The bias of the error lengthens lifetimes by $c\sigma_s^2\sin^2(\theta)/(4\| \x_N-\x_a\|_2)$ to leading order, but is usually negligible.%

\section*{Acknowledgements}
The authors would like to thank Freya Hartmann and the PET radiographers (Radiologiefachpersonen) of the University Hospital Zurich; the radiochemistry and radiopharmacy teams of the Center for Radiopharmaceutical Sciences at the Paul Scherrer Institute, particularly Nicholas P. van der Meulen, Martin Béhé, Alain Blanc, Anzhelika Moiseeva, Pascal Grundler, and Alexander Sommerhalder, for the production and radiolabelling of $^{44}\mathrm{Sc}$-FAPI-04; as well as the Radiopharmaceutical Sciences group (Roger Schibli) of the Institute of Pharmaceutical Sciences and Paolo Crivelli of the Institute for Particle Physics and Astrophysics at ETH Zurich for their support.

{
\tiny
\printbibliography

@article{avachat2024ortho,
  title={Ortho-positronium lifetime for soft-tissue classification},
  author={Avachat, Ashish V and Mahmoud, Kholod H and Leja, Anthony G and Xu, Jiajie J and Anastasio, Mark A and Sivaguru, Mayandi and Di Fulvio, Angela},
  journal={Sci. Rep.},
  volume={14},
  number={1},
  eid={21155},
  year={2024},
  publisher={Nature Publishing Group UK London}
}

@article{kotera2005,
title = {Measurement of positron lifetime to probe the mixed molecular states of liquid water},
journal = {Phys. Lett. A},
volume = {345},
number = {1--3},
pages = {184-190},
year = {2005},
issn = {0375-9601},
doi = {https://doi.org/10.1016/j.physleta.2005.07.018},
url = {https://www.sciencedirect.com/science/article/pii/S0375960105011035},
author = {Katsushige Kotera and Tadashi Saito and Taku Yamanaka},
}

@article{istratov1999,
    author = {Istratov, Andrei A. and Vyvenko, Oleg F.},
    title = {Exponential analysis in physical phenomena},
    journal = {Rev. Sci. Instrum.},
    volume = {70},
    number = {2},
    pages = {1233-1257},
    year = {1999},
    month = {02},
    issn = {0034-6748},
    doi = {10.1063/1.1149581},
    url = {https://doi.org/10.1063/1.1149581},
    eprint = {https://pubs.aip.org/aip/rsi/article-pdf/70/2/1233/19237413/1233_1_online.pdf},
}

@article{steinberger_positronium_2024,
  title   = {Positronium lifetime validation measurements using a long-axial field-of-view positron emission tomography scanner},
  author  = {Steinberger, William M. and Mercolli, Lorenzo and Breuer, Johannes and Sari, Hasan and Parzych, Szymon and Niedzwiecki, Szymon and Lapkiewicz, Grzegorz and Moskal, Pawe{\l} and St{\k{e}}pie{\'n}, Ewa and Rominger, Axel and Shi, Kuangyu and Conti, Maurizio},
  journal = {EJNMMI Phys.},
  volume  = {11},
  number  = {1},
  pages   = {76},
  year    = {2024},
  doi     = {10.1186/s40658-024-00678-4}
}

@ARTICLE{mercolli_first_2025,
AUTHOR={Mercolli, Lorenzo  and Steinberger, William M.  and Grundler, Pascal V.  and Moiseeva, Anzhelika  and Braccini, Saverio  and Conti, Maurizio  and Moskal, Paweł  and Rathod, Narendra  and Rominger, Axel  and Sari, Hasan  and Schibli, Roger  and Seifert, Robert  and Shi, Kuangyu  and Stepień, Ewa Ł.  and van der Meulen, Nicholas P. }, 
TITLE={First positronium lifetime imaging with scandium-44 on a long axial field-of-view {PET/CT}},
JOURNAL={Front. Nucl. Med.}, 
VOLUME={5},
EID={1648621},
YEAR={2025},
URL={https://www.frontiersin.org/journals/nuclear-medicine/articles/10.3389/fnume.2025.1648621},
DOI={10.3389/fnume.2025.1648621},  
ISSN={2673-8880},
}

@article{cash_parameter_1979,
  title   = {Parameter estimation in astronomy through application of the likelihood ratio},
  author  = {Cash, Webster},
  journal = {Astrophys. J.},
  volume  = {228},
  pages   = {939--947},
  year    = {1979}
}

@article{lu_relatively_2018,
  title   = {Relatively smooth convex optimization by first-order methods, and applications},
  author  = {Lu, Haihao and Freund, Robert M. and Nesterov, Yurii},
  journal = {SIAM J. Optim.},
  volume  = {28},
  number  = {1},
  pages   = {333--354},
  year    = {2018}
}

@article{lindner_development_2018,
  title   = {Development of quinoline-based theranostic ligands for the targeting of fibroblast activation protein},
  author  = {Lindner, Thomas and Loktev, Anastasia and Altmann, Annette and Giesel, Frederik and Kratochwil, Clemens and J\"ager, Diana and Marm\'e, Frederik and Debus, J\"urgen and Haberkorn, Uwe},
  journal = {J. Nucl. Med.},
  volume  = {59},
  number  = {9},
  pages   = {1415--1422},
  year    = {2018}
}

@article{kansy_microcomputer_1996,
  title   = {Microcomputer program for analysis of positron annihilation lifetime spectra},
  author  = {Kansy, Jerzy},
  journal = {Nucl. Instrum. Methods Phys. Res. A},
  volume  = {374},
  number  = {2},
  pages   = {235--244},
  year    = {1996}
}

@article{kirkegaard_positronfit_1974,
  title   = {{POSITRONFIT} extended: a new version of a program for analysing positron lifetime spectra},
  author  = {Kirkegaard, Peter and Eldrup, Morten},
  journal = {Comput. Phys. Commun.},
  volume  = {7},
  number  = {7},
  pages   = {401--409},
  year    = {1974}
}

@article{shukla_analysis_1993,
  title   = {Analysis of positron lifetime spectra using quantified maximum entropy and a general linear filter},
  author  = {Shukla, Abhay and Peter, Martin and Hoffmann, Laurent},
  journal = {Nucl. Instrum. Methods Phys. Res. A},
  volume  = {335},
  number  = {1--2},
  pages   = {310--317},
  year    = {1993}
}

@article{vandermeulen_cyclotron_2015,
  title   = {Cyclotron production of {$^{44}$Sc}: from bench to bedside},
  author  = {van der Meulen, Nicholas P. and Bunka, Maruta and Domnanich, Katharina A. and M{\"u}ller, Cristina and Haller, Stephanie and Vermeulen, Christiaan and T{\"u}rler, Andreas and Schibli, Roger},
  journal = {Nucl. Med. Biol.},
  volume  = {42},
  number  = {9},
  pages   = {745--751},
  year    = {2015}
}

@article{mercolli2025vivo,
  title={In vivo voxel-wise positronium lifetime imaging of thyroid cancer using clinically routine {I-124} {PET/CT}},
  author={Mercolli, Lorenzo and Steinberger, William M. and L{\"a}ppchen, Tilman and Amon, Michelle and Bregenzer, Carola and Conti, Maurizio and Felgosa Cardoso, {\^A}ngelo R. and Mingels, Clemens and Moskal, Pawe{\l} and Rathod, Narendra and Sari, Hasan and St{\k{e}}pie{\'n}, Ewa {\L}. and Weidner, Sabine and Rominger, Axel and Shi, Kuangyu and Seifert, Robert},
  journal={EANM Innov.},
  volume={2},
  eid={100017},
  month=mar,
  year={2026},
  doi={10.1016/j.eanmi.2025.100017}
}

@article{mercolli2026vivo,
  title={In vivo positronium lifetime measurements with intravenous tracer administration and a long axial field-of-view {PET/CT}},
  author={Mercolli, Lorenzo and Steinberger, William M and Sari, Hasan and Afshar-Oromieh, Ali and Caobelli, Federico and Conti, Maurizio and Cardoso, {\^A}ngelo R Felgosa and Mingels, Clemens and Moskal, Pawe{\l} and Pyka, Thomas and others},
  journal={IEEE Trans. Radiat. Plasma Med. Sci.},
  year={2026},
  doi={10.1109/TRPMS.2026.3687923},
  publisher={IEEE}
}

@book{stoica_spectral_2005,
	address = {Upper Saddle River, NJ},
	title = {Spectral {Analysis} of {Signals}},
	isbn = {978-0-13-113956-5},
	language = {English},
	publisher = {Prentice Hall},
	author = {Stoica, Petre and Moses, Randolph L.},
	year = {2005},
}

@article{hua_matrix_1990,
	title = {Matrix pencil method for estimating parameters of exponentially damped/undamped sinusoids in noise},
	volume = {38},
	issn = {0096-3518},
	url = {https://ieeexplore.ieee.org/document/56027},
	doi = {10.1109/29.56027},
	number = {5},
	urldate = {2026-09-10},
	journal = {IEEE Trans. Acoust., Speech, Signal Process.},
	author = {Hua, Y. and Sarkar, T. K.},
	month = may,
	year = {1990},
	pages = {814--824},
}

@inproceedings{dulski2020,
	address = {Prague},
	title = {{PALS} {Avalanche} - {A} {New} {PAL} {Spectra} {Analysis} {Software}},
	volume = {137},
	number = {2},
	url = {http://przyrbwn.icm.edu.pl/APP/PDF/137/app137z2p22.pdf},
	doi = {10.12693/APhysPolA.137.167},
	urldate = {2026-04-07},
	booktitle = {Acta Phys. Pol. A},
	author = {Dulski, K. and {J-PET Collaboration}},
	month = feb,
	year = {2020},
	pages = {167--170},
}

@article{moskal2021,
	title = {Positronium imaging with the novel multiphoton {PET} scanner},
	volume = {7},
	url = {https://www.science.org/doi/10.1126/sciadv.abh4394},
	doi = {10.1126/sciadv.abh4394},
	number = {42},
	urldate = {2026-04-07},
	journal = {Sci. Adv.},
	author = {Moskal, Paweł and Dulski, Kamil and Chug, Neha and Curceanu, Catalina and Czerwiński, Eryk and Dadgar, Meysam and Gajewski, Jan and Gajos, Aleksander and Grudzień, Grzegorz and Hiesmayr, Beatrix C. and Kacprzak, Krzysztof and Kapłon, Łukasz and Karimi, Hanieh and Klimaszewski, Konrad and Korcyl, Grzegorz and Kowalski, Paweł and Kozik, Tomasz and Krawczyk, Nikodem and Krzemień, Wojciech and Kubicz, Ewelina and Małczak, Piotr and Niedźwiecki, Szymon and Pawlik-Niedźwiecka, Monika and Pędziwiatr, Michał and Raczyński, Lech and Raj, Juhi and Ruciński, Antoni and Sharma, Sushil and {Shivani} and Shopa, Roman Y. and Silarski, Michał and Skurzok, Magdalena and Stępień, Ewa Ł. and Szczepanek, Monika and Tayefi, Faranak and Wiślicki, Wojciech},
	month = oct,
	year = {2021},
	pages = {eabh4394},
}

@article{provencher1982,
	title = {{CONTIN}: {A} general purpose constrained regularization program for inverting noisy linear algebraic and integral equations},
	volume = {27},
	issn = {0010-4655},
	shorttitle = {{CONTIN}},
	url = {https://www.sciencedirect.com/science/article/pii/0010465582901746},
	doi = {10.1016/0010-4655(82)90174-6},
	number = {3},
	urldate = {2026-06-17},
	journal = {Comput. Phys. Commun.},
	author = {Provencher, Stephen W.},
	month = sep,
	year = {1982},
	pages = {229--242},
}

@inproceedings{kyrillidis2013,
	address = {Atlanta, GA, USA},
	series = {{ICML}'13},
	title = {Sparse projections onto the simplex},
	urldate = {2026-04-07},
	booktitle = {Proc. 30th Int. Conf. Mach. Learn., Vol. 28},
	publisher = {JMLR.org},
	author = {Kyrillidis, Anastasios and Becker, Stephen and Cevher, Volkan and Koch, Christoph},
	month = jun,
	year = {2013},
	pages = {235--243},
}

@article{li2020,
	title = {Methods for {Sparse} and {Low}-{Rank} {Recovery} under {Simplex} {Constraints}},
	volume = {30},
	issn = {1017-0405},
	url = {https://www.researchwithrutgers.com/en/publications/methods-for-sparse-and-low-rank-recovery-under-simplex-constraint/},
	doi = {10.5705/ss.202016.0220},
	language = {English (US)},
	number = {2},
	urldate = {2026-04-07},
	journal = {Stat. Sin.},
	publisher = {Institute of Statistical Science},
	author = {Li, Ping and Rangapuram, Syama Sundar and Slawski, Martin},
	month = apr,
	year = {2020},
	pages = {557--577},
}

@article{huang2024,
	title = {{SPLIT}: {Statistical} {Positronium} {Lifetime} {Image} {Reconstruction} via {Time}-{Thresholding}},
	volume = {43},
	issn = {1558-254X},
	shorttitle = {{SPLIT}},
	url = {https://ieeexplore.ieee.org/document/10412150},
	doi = {10.1109/TMI.2024.3357659},
	number = {6},
	urldate = {2026-04-07},
	journal = {IEEE Trans. Med. Imag.},
	author = {Huang, Bangyan and Li, Tiantian and Ariño-Estrada, Gerard and Dulski, Kamil and Shopa, Roman Y. and Moskal, Pawel and Stępień, Ewa and Qi, Jinyi},
	month = jun,
	year = {2024},
	pages = {2148--2158},
}

@article{huang2025,
	title = {Fast high-resolution lifetime image reconstruction for positron lifetime tomography},
	volume = {8},
	copyright = {2025 The Author(s)},
	issn = {2399-3650},
	url = {https://www.nature.com/articles/s42005-025-02100-6},
	doi = {10.1038/s42005-025-02100-6},
	language = {en},
	number = {1},
	urldate = {2026-04-07},
	journal = {Commun. Phys.},
	author = {Huang, Bangyan and Wang, Zipai and Zeng, Xinjie and Goldan, Amir H. and Qi, Jinyi},
	month = apr,
	year = {2025},
	pages = {181},
}

@article{moskal2024,
	title = {Positronium image of the human brain in vivo},
	volume = {10},
	url = {https://www.science.org/doi/10.1126/sciadv.adp2840},
	doi = {10.1126/sciadv.adp2840},
	number = {37},
	urldate = {2026-04-07},
	journal = {Sci. Adv.},
	author = {Moskal, Paweł and Baran, Jakub and Bass, Steven and Choiński, Jarosław and Chug, Neha and Curceanu, Catalina and Czerwiński, Eryk and Dadgar, Meysam and Das, Manish and Dulski, Kamil and Eliyan, Kavya V. and Fronczewska, Katarzyna and Gajos, Aleksander and Kacprzak, Krzysztof and Kajetanowicz, Marcin and Kaplanoglu, Tevfik and Kapłon, Łukasz and Klimaszewski, Konrad and Kobylecka, Małgorzata and Korcyl, Grzegorz and Kozik, Tomasz and Krzemień, Wojciech and Kubat, Karol and Kumar, Deepak and Kunikowska, Jolanta and Mączewska, Joanna and Migdał, Wojciech and Moskal, Gabriel and Mryka, Wiktor and Niedźwiecki, Szymon and Parzych, Szymon and del Rio, Elena P. and Raczyński, Lech and Sharma, Sushil and Shivani, Shivani and Shopa, Roman Y. and Silarski, Michał and Skurzok, Magdalena and Tayefi, Faranak and Ardebili, Keyvan T. and Tanty, Pooja and Wiślicki, Wojciech and Królicki, Leszek and Stępień, Ewa Ł.},
	month = sep,
	year = {2024},
	pages = {eadp2840},
}

@article{shibuya2020,
	title = {Oxygen sensing ability of positronium atom for tumor hypoxia imaging},
	volume = {3},
	copyright = {2020 The Author(s)},
	issn = {2399-3650},
	url = {https://www.nature.com/articles/s42005-020-00440-z},
	doi = {10.1038/s42005-020-00440-z},
	language = {en},
	number = {1},
	urldate = {2026-04-07},
	journal = {Commun. Phys.},
	author = {Shibuya, Kengo and Saito, Haruo and Nishikido, Fumihiko and Takahashi, Miwako and Yamaya, Taiga},
	month = oct,
	year = {2020},
	pages = {173},
}

@article{moskal2025,
	title = {Positronium {Imaging}: {History}, {Current} {Status}, and {Future} {Perspectives}},
	volume = {9},
	issn = {2469-7303},
	shorttitle = {Positronium {Imaging}},
	url = {https://ieeexplore.ieee.org/document/11052872},
	doi = {10.1109/TRPMS.2025.3583554},
	number = {8},
	urldate = {2026-04-07},
	journal = {IEEE Trans. Radiat. Plasma Med. Sci.},
	author = {Moskal, Paweł and Bilewicz, Aleksander and Das, Manish and Huang, Bangyan and Khreptak, Aleksander and Parzych, Szymon and Qi, Jinyi and Rominger, Axel and Seifert, Robert and Sharma, Sushil and Shi, Kuangyu and Steinberger, William M. and Walczak, Rafał and Stępień, Ewa},
	month = nov,
	year = {2025},
	pages = {981--1001},
}

@article{gu2019,
	title = {Accurate and informative analysis of positron annihilation lifetime spectra by using {Markov} {Chain} {Monte}-{Carlo} {Bayesian} inference method},
	volume = {928},
	issn = {0168-9002},
	url = {https://www.sciencedirect.com/science/article/pii/S0168900219302451},
	doi = {10.1016/j.nima.2019.02.056},
	urldate = {2026-04-07},
	journal = {Nucl. Instrum. Methods Phys. Res. A},
	author = {Gu, B. C. and Zhang, W. S. and Liu, J. D. and Zhang, H. J. and Ye, B. J.},
	month = jun,
	year = {2019},
	pages = {37--42},
}

@article{shibuya2022,
	title = {Using inverse {Laplace} transform in positronium lifetime imaging},
	volume = {67},
	issn = {0031-9155},
	url = {https://doi.org/10.1088/1361-6560/ac499b},
	doi = {10.1088/1361-6560/ac499b},
	language = {en},
	number = {2},
	urldate = {2026-04-07},
	journal = {Phys. Med. Biol.},
	author = {Shibuya, Kengo and Saito, Haruo and Tashima, Hideaki and Yamaya, Taiga},
	month = jan,
	year = {2022},
	eid = {025009},
}

@article{pascual-izarra2009,
	title = {Advanced fitting algorithms for analysing positron annihilation lifetime spectra},
	volume = {603},
	issn = {0168-9002},
	url = {https://www.sciencedirect.com/science/article/pii/S0168900209002964},
	doi = {10.1016/j.nima.2009.01.205},
	number = {3},
	urldate = {2026-04-07},
	journal = {Nucl. Instrum. Methods Phys. Res. A},
	author = {Pascual-Izarra, Carlos and Dong, Aurelia W. and Pas, Steven J. and Hill, Anita J. and Boyd, Ben J. and Drummond, Calum J.},
	month = may,
	year = {2009},
	pages = {456--466},
}

@article{mitchell2018,
	title = {Shedding {New} {Light} on {Nanostructured} {Catalysts} with {Positron} {Annihilation} {Spectroscopy}},
	volume = {2},
	copyright = {© 2018 WILEY-VCH Verlag GmbH \& Co. KGaA, Weinheim},
	issn = {2366-9608},
	url = {https://onlinelibrary.wiley.com/doi/abs/10.1002/smtd.201800268},
	doi = {10.1002/smtd.201800268},
	language = {en},
	number = {12},
	urldate = {2026-04-07},
	journal = {Small Methods},
	author = {Mitchell, Sharon and Gerchow, Lars and Warringham, Robbie and Crivelli, Paolo and Pérez-Ramírez, Javier},
	year = {2018},
	eid = {1800268},
}

@article{coleman1972,
	title = {A method of improving the statistical accuracy in lifetime measurements on positrons annihilating in gases},
	volume = {5},
	issn = {0022-3735},
	url = {https://doi.org/10.1088/0022-3735/5/4/023},
	doi = {10.1088/0022-3735/5/4/023},
	language = {en},
	number = {4},
	urldate = {2026-04-07},
	journal = {J. Phys. E: Sci. Instrum.},
	author = {Coleman, P. G. and Griffith, T. C. and Heyland, G. R.},
	month = apr,
	year = {1972},
	pages = {376},
}

@article{hourlier2024,
	title = {Experimental {Uses} of {Positronium} and {Potential} for {Biological} {Applications}},
	volume = {8},
	issn = {2469-7303},
	url = {https://ieeexplore.ieee.org/document/10543075},
	doi = {10.1109/TRPMS.2024.3407981},
	number = {6},
	urldate = {2026-04-07},
	journal = {IEEE Trans. Radiat. Plasma Med. Sci.},
	author = {Hourlier, A. and Boisson, F. and Brasse, D.},
	month = jul,
	year = {2024},
	pages = {581--594},
}

@article{zeimpekis2022,
	title = {{NEMA} {NU} 2–2018 performance evaluation of a new generation 30-cm axial field-of-view {Discovery} {MI} {PET}/{CT}},
	volume = {49},
	issn = {1619-7089},
	url = {https://doi.org/10.1007/s00259-022-05751-7},
	doi = {10.1007/s00259-022-05751-7},
	language = {en},
	number = {9},
	urldate = {2026-01-21},
	journal = {Eur. J. Nucl. Med. Mol. Imaging},
	author = {Zeimpekis, Konstantinos G. and Kotasidis, Fotis A. and Huellner, Martin and Nemirovsky, Alexandra and Kaufmann, Philipp A. and Treyer, Valerie},
	month = jul,
	year = {2022},
	pages = {3023--3032},
}

@article{beck2009a,
	title = {A {Fast} {Iterative} {Shrinkage}-{Thresholding} {Algorithm} for {Linear} {Inverse} {Problems}},
	volume = {2},
	url = {https://epubs.siam.org/doi/10.1137/080716542},
	doi = {10.1137/080716542},
	number = {1},
	urldate = {2022-11-01},
	journal = {SIAM J. Imaging Sci.},
	author = {Beck, Amir and Teboulle, Marc},
	month = jan,
	year = {2009},
	pages = {183--202},
}
}

\end{document}